\documentclass[12pt]{article}

\usepackage{lipsum} % For generating dummy text
\usepackage{graphicx} % For including images
\usepackage{amsmath} % For typesetting mathematical equations
\usepackage{amsfonts} % For mathematical fonts
\usepackage{amssymb} % For mathematical symbols
\usepackage[hidelinks]{hyperref}
\usepackage{hyperref} % For hyperlinks
\usepackage{cleveref} % For clever references
\usepackage{booktabs} % For tables
\usepackage{float} % For fixed table placement
\usepackage{xcolor}
\usepackage{comment}
\title{Particle confinement in magnetic cusp plasmas}
\author{Jan Scheffel\textsuperscript{1,2}\\[1ex]
\small\textsuperscript{1}Novatron Fusion Group AB, Stockholm, Sweden\\
\small\textsuperscript{2}KTH Royal Institute of Technology, SE-100 44 Stockholm, Sweden}

\date{}
\begin{document}

\maketitle

\begin{abstract}
    % Your abstract goes here  

\noindent An analytical model for the particle confinement time of plasma cusps, including the Novatron configuration, is presented. Owing to the magnetic field nulls, confinement is determined by the combined effects of effusion and diffusion. Effusion depends on the breakdown of adiabaticity and on the magnetic geometry of the loss channels in the central cusp region. Since electrons remain adiabatic in a region where ions become non-adiabatic, the two species are lost by different mechanisms. The ambipolar potential is determined self-consistently as the
externally applied potential outside the cusp throats is increased from zero to values that strongly plug the ions. Without plugging, confinement at fusion-relevant parameters is set by turbulent inward radial diffusion together with collisional losses from the bulk plasma. Under strong plugging, the density profile flattens and the turbulent inflow is strongly reduced. The overall particle confinement time is then set by bulk plasma collisional losses of adiabatic electrons and ions.

\end{abstract}

\section{Introduction - cusp particle confinement}
Plasma particle confinement in magnetic cusps, like the Novatron [17], is governed by multiple processes, both classical and turbulent. A main difference from magnetic mirror configurations is the occurrence of magnetic nulls, or O-points, near the centre. Whereas mirror confinement relies on the conservation of the first adiabatic invariant $\mu$ (the magnetic moment), the O-point region of the cusp inhibits $\mu$ conservation, creating randomized particle motion. Particle loss from this region, via the line and point cusp 'holes', is rapid, thus rendering the cusp density profile hollow. Since the breakdown of $\mu$ conservation depends on the Larmor radius, the non-adiabatic region is much smaller for electrons than for ions. 

The cusp plasma is therefore confined in \textit{three domains}; the innermost region where both electrons and ions are non-adiabatic, the intermediate region where electrons are adiabatic and ions are non-adiabatic, and the outer fully adiabatic bulk plasma region; see Figure 1 which shows a biconic cusp. The plasma may be considered magnetized everywhere, for all but very cold and dense magnetically confined plasmas, except for in a small volume near the O-point. This can be seen from the collisionality parameter requirement
\begin{equation}
	\omega_{ci}\tau_{ii} = 2.1 \cdot10^{21}\frac{BT_i^{3/2}}{n \ln \Lambda}\sqrt{\frac{m_p}{m_i}} \gg 1 \;,
\end{equation}
where $\omega_{ci} = eB/m_i$ is the ion cyclotron frequency, $\tau_{ii}$ the ion-ion collision time, $n$ the characteristic bulk plasma density (m$^{-3}$), $B$ the magnetic field (T), $T_i$ the ion temperature (eV), $\ln \Lambda \approx 32.2+\ln (T_e/\sqrt n)$ is the Coulomb logarithm, $m_p$ and $m_i$ are the proton and ion masses, respectively.

Analytical estimates of cusp losses have a long history. Grad's early work
established the single-particle trapping picture in cusped geometries and
emphasized the special role of non-adiabatic motion near the magnetic null
[19]. Much of the subsequent theory, reviewed by Spalding [20] and Haines
[22], concerned high-$\beta$ cusps with a nearly field-free plasma separated
from the external magnetic field by a thin sheath. In such models the loss
rate is essentially a thermal particle flux through an effective cusp aperture,
so that the predicted confinement depends sensitively on the assumed sheath
or loss-hole width. 

Kaye [21] derived analytical particle and energy loss rates
for Maxwellian plasmas in plane and axisymmetric $\beta=1$ cusps, including
an additional adiabatic invariant and the dependence on external mirror ratio,
but without electric fields. 

For low-$\beta$ line cusps, Hershkowitz, Leung and
Romesser [18] obtained the well-known steady leakage full width
$4(r_{Le}r_{Li})^{1/2}$, rather than a width of order the ion Larmor radius.
The importance of the sheath structure and of electrostatic fields was stressed
in the review by Haines [22]. Monte Carlo calculations by Ohsawa and
Kamimura [23], including collisions and spatially varying magnetic fields,
found for an unplugged cusp a confinement time proportional to the plasma
radius divided by the mean particle speed, in approximate agreement with the
analytical cusp-loss theory of Kaye. Electrostatic plugging was later analysed
as a means of reducing cusp losses; a broad review of magnetic-electrostatic
plasma confinement (MEPC) was given by Dolan [24]. Most treatments address a
particular loss regime. The purpose of the present work is instead to combine,
in one reduced analytical model, magnetized bulk-plasma loss, transport into
the non-adiabatic region, direct cusp effusion and the globally determined
ambipolar potential.

\begin{figure}[h!]
	\centering
	\includegraphics[width=3.5in]{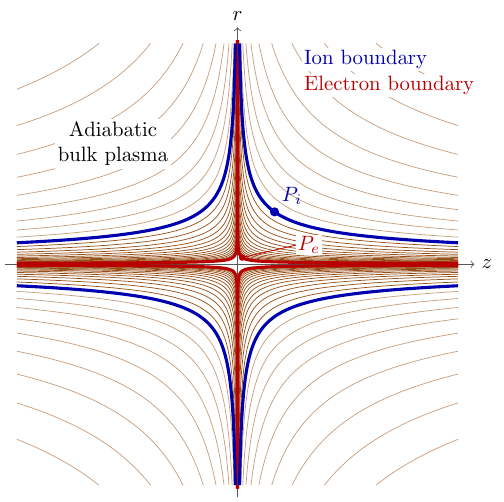}
	\caption{Cusp non-adiabatic boundaries, given by
flux surfaces $r^2z=\text{const}$ of the local cusp model. For the fusion case in Table 1, the ion boundary
has closest approach $d_P=0.32$ m at $P_i$, the electron boundary
$d_{P,e}=0.041$ m at $P_e$. Thinner contours are intermediate flux surfaces,
spaced logarithmically, bounding the region in which the electrons are still
magnetized while the ions are not. Outer contours are flux surfaces in the adiabatic bulk plasma. 
The ion and electron non-adiabatic throat dimensions
$\delta_{L,na}$, $\delta_{p,na}$ and $\delta_{L,e}$, $\delta_{p,e}$,
respectively, are defined at $r=R_r$ and $|z|=R_z$ and are off scale here.}
\end{figure}

Due to the parallel density and magnetic field gradients in the inner bulk plasma region, interchange instability driven turbulent diffusion will dominate over inward classically driven diffusion, thus feeding the loss channel effusion in the non-adiabatic region. Electrostatically plugged cusp cells feature long confinement times, thus particle collisions and associated energy diffusion in velocity space become important. 

With the above basic physical processes in mind, we model \textit{global}, ambipolar cusp particle confinement by distinguishing between the magnetized bulk plasma and the inner regions where the particles are non-adiabatic. The characteristic bulk-ion confinement time is denoted by $\tau_{Coul}$, whereas $\tau_{na}^{tot}=\tau_{na}+\tau_{na}^{coll}$ denotes the total ion confinement time of the inner region, including the effects of geometrical effusion and, when an ion barrier is present, collisional replenishment of the escaping part of the distribution. We write the total particle loss rate as
\begin{equation}
    \frac{dN}{dt}=-\frac{N_b}{\tau_{Coul}}-\frac{N_{na}}{\tau_{na}^{tot}} \; .
\end{equation}
Here $N=N_b+N_{na}$ denotes the total number of particles, ions plus electrons, with $N_b$ and $N_{na}$ denoting the particle inventories of the bulk and inner non-adiabatic ion regions, respectively. Quasineutrality implies equal ion and electron inventories and global ambipolarity also implies equal net ion and electron loss rates.

We may thus define the global cusp particle confinement time as
\begin{equation}
    \frac{1}{\tau_{cusp}}=\frac{1-f}{\tau_{Coul}}+\frac{f}{\tau_{na}^{tot}} \; .
\end{equation}
We define $f\equiv N_{na}/N$ and evaluate it from the stationary
balance between transport into the inner region and ion loss
from that region:
\begin{equation}
    \frac{dN_{na}}{dt}=\frac{N_b}{\tau_{tr}}-\frac{N_{na}}{\tau_{na}^{tot}}=0 \; ,
\end{equation}
where $N_b/\tau_{\rm tr}$ is the net rate of particle transfer
from the bulk to the non-adiabatic region. Thus
\begin{equation}
    f=\frac{\tau_{na}^{tot}}{\tau_{na}^{tot}+\tau_{tr}} \; .
\end{equation}
Classical and turbulent diffusion contribute in parallel to the
net inward particle flux. For a hollow profile, this flux is driven
by the density difference $n-n_{na}$ between the bulk and the
non-adiabatic region. The transfer rate per bulk particle therefore
contains the fractional density difference $g_n=(n-n_{na})/n$,
giving
\begin{equation}
  \frac{1}{\tau_{\rm tr}}
  \approx g_n\left(
    \frac{1}{\tau_{\rm class}}+\frac{1}{\tau_{\rm turb}}
  \right).
\end{equation}
The two characteristic times are evaluated in Sections~2.3 and~2.4.
Combining Eqs. (3) and (5) gives
\begin{equation}
    \tau_{cusp}=\frac{\tau_{na}^{tot}+\tau_{tr}}{1+\tau_{tr}/\tau_{Coul}} \; .
\end{equation}
In the absence of effective ion plugging, $\tau_{na}^{tot}=\tau_{na}$, being the confinement time related to plasma effusion through the cusp throats alone. The expression for $\tau_{na}^{tot}$ in the general case is derived in Section 2.2.1. 

Plasma electron and ion losses are assumed ambipolar, and the corresponding potential is here determined from equality of the \textit{total} ion and electron loss rates. This condition applies to the sum of the losses over all channels. Ambipolarity refers to particles actually lost from the global confined system, that is particles reaching the wall or expander beyond the plugged cell. For related treatments of ambipolar particle transport in tandem mirrors, see [16].

\section{Confinement times}
A complete model for the cusp particle confinement time $\tau_{cusp}$ is thus obtained from Eqs. (6) and (7) if the confinement times $\tau_{Coul}$, $\tau_{na}^{tot}$, $\tau_{class}$ and $\tau_{turb}$ can be calculated. We will now determine expressions for these.

\subsection{$\tau_{Coul}$}
For adiabatic \textit{bulk plasma} particles, lost through \textit{line cusp throats}, we employ, in the absence of external ion-plugging electrostatic or ponderomotive fields, the standard estimate for ion confinement in a magnetic mirror [12]:
\begin{equation}
	\tau_{Coul} = 0.87 \tau_{ii}  \ln {(R_M)}  \; ,
\end{equation}
where $R_M$ is the mirror ratio and $\tau_{ii}$ is the ion-ion collision time. If a positive, electrostatic potential $\Phi$, or a ponderomotive potential
$\Psi/q$ (both in units of V), is applied externally to the cusp cells, the ion confinement time is modelled by Cohen et
al [13], with the effective ion barrier $\Phi_{\text{eff}} = \Phi + \Psi/q - \phi_0$,
where $\phi_0$ is the characteristic electrostatic potential of the cusp
region:
\begin{equation}
	\tau_{Coul} = \tau_{ii} \frac{\sqrt{\pi}}{2} \frac{R_M+1}{R_M} \ln(2R_M+2)(\Phi_{\text{eff}}/T_i)e^{\Phi_{\text{eff}}/T_i} \; .
\end{equation}

Equation (9) is an asymptotic result, valid for
$\Phi_{\text{eff}}/T_i \gtrsim 1$; it falls below the unplugged estimate of
Eq. (8) for $\Phi_{\text{eff}}/T_i < 0.37$ at $R_M=5$, and we therefore take
$\tau_{Coul}$ as the larger of Eqs. (8) and (9). Where different external
potentials are applied at different throats, $\Phi_{\text{eff}}$ is the barrier
of the channel under consideration, that is the lowest barrier among the throats.

The confinement time $\tau_{Coul}$ will in the following denote the \textit{ion} confinement time of the magnetized bulk plasma. The loss of magnetized electrons is treated separately below by an electron Pastukhov--Cohen confinement time. The common electrostatic potential $\phi_0$ is then determined by global ambipolarity between the total ion and electron losses.

\subsection{$\tau_{na}$}

We denote by $n$ the characteristic bulk density of either species
and by $n_{na}$ the characteristic density of either species in the
ion non-adiabatic region. Quasineutrality implies equal electron and
ion densities within each region. The smaller electron non-adiabatic
region is taken to have the same characteristic density $n_{na}$; its
smaller particle inventory is accounted for by its smaller volume
$V_{na,e}$.

The particle confinement time associated with the ion non-adiabatic
cusp region, with volume $V_{na}$, is then written
\begin{equation}
    \tau_{na}=\frac{2n_{na}V_{na}}{F_{na}} \; ,
\label{eq:A2}
\end{equation}
where the particle loss rate $F_{na}$ is discussed below. 

Miyamoto [1,2] uses, when deriving a somewhat oversimplified expression for $\tau_{na}$ for biconic cusp geometry, a linear local model magnetic field $\textbf{B} = (-q_0r,0,2q_0z)$, with $q_0$ constant. The corresponding magnetic flux function is $\psi(r,\theta,z)=rA_\theta=q_0r^2z$. This field is divergence- and curl-free, as it should, and approximately reproduces the topology and symmetry of the cusp. It may be regarded as an accurate approximation of a biconical cusp in a region near the cusp center, whereas it is more approximative away from this region.

To allow for different radial and axial cusp dimensions, we denote by $R_r$
the radial distance from the magnetic null to the line-cusp throat and by
$R_z$ the axial distance from the null to either point-cusp throat. The
magnetic field $B_{cusp}$ is defined at the line-cusp throat. The symmetric
case used in the numerical examples corresponds to $R_r=R_z$.

The volume $V_{na}$ of a simple biconic cusp plasma is
\begin{equation}
    V_{na}=\pi R_r^2\delta_{L,na}\left(\ln\left(\frac{2R_z}{\delta_{L,na}}\right)+1\right) \; .
\label{eq:A5}
\end{equation}
In Appendix A we derive this formula and the corresponding volume for
a Novatron double-cusp plasma, as well as other geometrical relations
appearing in the present section. The generic line-cusp width $\delta_L$ and point-cusp radius $\delta_p$ used to characterize a
flux surface in the local cusp geometry are also illustrated there.

The total particle loss rate associated with non-adiabatic ion effusion is

\begin{equation}
	F_{na}=2\left[
	\sum_{k=1}^{N_L}\Gamma_{Li}^k\,2\pi {R_r}\delta_{L,na}+
	\sum_{k=1}^{N_p}\Gamma_{pi}^k\,\pi\delta_{p,na}^2
	\right] .
\label{eq:A1}
\end{equation}

Here $N_L$ and $N_p$ denote the numbers of line and point cusps. A biconic cusp has $N_L=1$ and $N_p=2$, whereas a Novatron double-cusp central cell has $N_L=2$ and $N_p=2$. We restrict the analysis to quasineutral plasmas with singly charged ions, so that $n_e=n_i=n_{na}$. The factor of two in Eqs. (10) and (12) accounts for the total ion-plus-electron particle inventory: each net ion loss is accompanied by one net electron loss, although the accompanying electron need not leave through the same non-adiabatic region. The ions are non-adiabatic throughout the inner region defined above, whereas over most of this region the electrons remain magnetized and adiabatic, becoming non-adiabatic only in a much smaller central subregion. Electron losses from the ion non-adiabatic region therefore have two contributions: loss-cone-limited escape of magnetized bulk electrons and direct effusion from the smaller electron non-adiabatic region.

It is understood that $\Gamma_{\alpha s}=n_\alpha\langle v\rangle_{\alpha s}$, where $\alpha$ stands for line ($L$) or point ($p$) cusp and $s$ for electrons ($e$) or ions ($i$). By $\langle v\rangle_{\alpha s}=\gamma_{\alpha s}v_{\alpha s}$ we denote an effective particle flow velocity through a cusp throat. The factor $\gamma_{\alpha s}$ is evaluated for the non-adiabatic geometry of the species whose direct effusion is being calculated.

It is shown in Appendix B that the effective line-cusp transmission factor may be approximated by
\begin{equation}
	\gamma_{Ls}\approx\frac{3\sqrt{3}\chi}{16}
	\left(\frac{\delta_{L,s}}{2R_r}\right)^{1/3} \; .
\end{equation}

Here $\delta_{L,i}\equiv\delta_{L,na}$, while $\delta_{L,e}$ denotes the corresponding full line-cusp width of the electron non-adiabatic region, and $1 \leq \chi \leq 2$ accounts for pitch-angle randomization due to the minimum-$B$ region. The local cusp model gives a point-cusp throat field
$B_{\mathrm{throat},p}\approx2(R_z/R_r)B_{cusp}$ and hence
\begin{equation}
	\gamma_{ps}\approx\frac{R_r}{2R_z}\gamma_{Ls}.
\end{equation}

As shown in Appendix A, the electrostatic-field-free 3D Maxwell particle flux is, for particles with mass $m_s$, temperature $T_s$ (in eV), and characteristic density $n_{na}$,
\begin{equation}
    \Gamma_{\alpha s0}=\gamma_{\alpha s} n_{na}\sqrt{\frac{8eT_s}{\pi m_s}} \; .
\end{equation}
These are reference fluxes; the electrostatic barriers are included below.

We now examine electric field effects on the confinement of both species, as needed for the ambipolarity condition of Section 2.2.1. The particles in the cusp may be affected by two electrostatic, or ponderomotive potential, fields. The first is the electrostatic potential $\Delta \phi = \phi_0-\phi_W > 0$, where $\phi_0$ is the characteristic potential of the non-adiabatic cusp region and $\phi_W$ is the potential at the wall, or expander, beyond the plugged cell. The second is a possible external potential $\Phi$ just outside the cusp throat, that could be an electrostatic potential field, or a ponderomotive potential field $\Psi/q$. The effective ion barrier is the rise from the cusp region to the top of the external potential, $\Phi_{\text{eff}}=\Phi-\phi_0$. We assume $\Phi \geq 0$ and $\Delta \phi>0$. For simplicity, we assume nearly isotropic Maxwellian velocity distributions $f(\textbf v)$ for the particle species. 

If we neglect collisions during the escape orbits, Eqs. (16) and (17)
below give the instantaneous flux of a Maxwellian population. Without
plugging no significant barrier exists, thus the whole outward hemisphere escapes,
and the escaping population is replenished by the inflow from the bulk
plasma. The flux is then a steady loss rate. Under strong plugging only the
velocity tail above the barrier escapes, and that tail can be replenished only by
collisions, on the time scale $\tau_{ii}$. The loss rate is then set by the
collision time rather than by the transit time. This case is treated in
Section 2.2.1.

The particles may encounter either of two cases at each cusp throat; $\Phi_{\text{eff}} \leq 0$ (no net ion barrier) and $\Phi_{\text{eff}}> 0$ (net ion barrier present). The corresponding electron and ion fluxes (with $\Delta \phi$ and $\Phi$ in units of V), including both effects of magnetic mirroring and electrostatic or ponderomotive fields, are derived in Appendix A:
%\vspace{0.2 cm}
\begin{equation}
    	\Gamma_{\alpha e} = \Gamma_{\alpha e 0}\, \exp\!\left(-\frac{(\Delta\phi)_\alpha}{T_e}\right) \, 
\end{equation}
and

\begin{equation}
	\Gamma_{\alpha i}=\Gamma_{\alpha i0} \exp\left(-\frac{\max(\Phi_{\alpha,\text{eff}},\,0)}{T_i}\right) .
\end{equation}
The two barriers are of different kinds, as can be seen in Figure 2. For an ion the highest point on the
escape path is the top of the external potential $\Phi$, so that ions are
confined by $\Phi_{\text{\text{eff}}} = \Phi - \phi_0$, as seen in Eq. (17). For an electron
the external potential is not a barrier but a well. It is accelerated through
the throat and into the plugged region, and is reflected there unless it can
climb the full potential drop to the wall. Electrons are therefore confined by
$\Delta\phi = \phi_0 - \phi_W$, as given by Eq. (16), and only those with
$\tfrac{1}{2}m_e v_\parallel^2 > e\,\Delta\phi$ are lost. The ambipolarity condition imposed below, in section 2.2.1, is thus a statement about the particles that leave the system, not about the gross flux crossing a throat.

The potentials $\phi_0$ and $\Delta\phi$ are characteristic values for the
non-adiabatic region and for the total drop to the system boundary,
respectively. No potential profile between them is required, since the
Boltzmann factors in Eqs. (16) and (17) depend only on the total energy
difference between the point at which the distribution is specified and the
highest point on the escape path. The analysis assumes that the
distributions are Maxwellian at $\phi_0$ and that the motion out to the
barrier is collisionless, so that the total energy $\tfrac{1}{2}mv^2 + q\phi$
is conserved along the orbit.

In Figure 2, the symbol $\phi_W$ denotes the potential at the point where an electron is
finally lost from the system. Since the electron potential energy is $-e\phi$,
this is the point of lowest potential along the escape path; in the present
scenario it is at the wall, but could also be located closer to the cusp throat.
 
\begin{figure}[h!]
	\centering
	\includegraphics[width=5.5in]{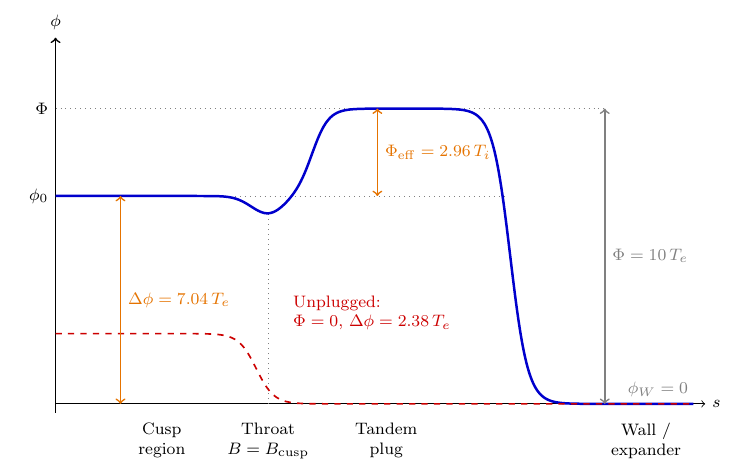}
	\caption{Electrostatic potential along a field line from the cusp region to the wall, using parameter values from the plugged case of Table 1, and for the
unplugged case (dashed). Ions escaping the cusp must overcome
$\Phi_{\text{eff}}=\Phi-\phi_0$. For electrons the plug is a
well rather than a barrier. Those unable to climb the full drop
$\Delta\phi=\phi_0-\phi_W$ to the wall are reflected at its outer end and
return through the throat. A shallow potential minimum at the throat,
associated with the reduced density there, does not alter this if it
remains above $\phi_W$.}
\end{figure}

Most electrons remain magnetized, including the electrons in the larger part of the ion non-adiabatic region. Their axial loss is described by the electron Pastukhov-Cohen confinement time [13],
\begin{equation}
	\tau_{eP}=\tau_{ee}\frac{\sqrt{\pi}}{4}\frac{2R_{Me}+1}{2R_{Me}}
	\ln(4R_{Me}+2)\left(\frac{\Delta\phi}{T_e}\right)
	\exp\left(\frac{\Delta\phi}{T_e}\right) .
\end{equation}
Here $R_{Me}$ is the effective mirror ratio for the magnetized electrons. In the numerical examples we take $R_{Me}=R_M$. The electron--electron collision time is $\tau_{ee}=3.3\cdot10^{11}T_e^{3/2}/(n\ln\Lambda)$ s.

In analogy with Eqs. (10) and (12), we define for the smaller \textit{electron} non-adiabatic subregion
\begin{equation}
	\begin{aligned}
	F_{na,e}&=\sum_{k=1}^{N_L}\Gamma_{Le}^k\,2\pi {R_r}\delta_{L,e}
	+\sum_{k=1}^{N_p}\Gamma_{pe}^k\,\pi\delta_{p,e}^{2},\\
	\tau_{na,e}&=\frac{n_{na}V_{na,e}}{F_{na,e}} .
	\end{aligned}
\end{equation}
The fluxes $\Gamma_{\alpha e}$ are given by Eq. (16), for the geometry of the electron non-adiabatic region. Global ambipolarity is imposed on the sum of the magnetized and non-adiabatic electron losses, as derived in Section 2.2.1. We now return to the \textit{ion} non-adiabatic region and determine its geometry.

In the present field geometry, for a biconic cusp, the point-cusp radius
$\delta_{p,na}$ of the ion non-adiabatic boundary is related to its
line-cusp width $\delta_{L,na}$, extending from $z=-\delta_{L,na}/2$ to
$z=\delta_{L,na}/2$ at $r=R_r$, as (see Appendix A)
\begin{equation}
	\delta_{p,na}^2=\frac{R_r^2}{2R_z}\delta_{L,na}.
\label{eq:A3}
\end{equation}
with $\delta_{L,na}$ determined below.

After specifying the external potential $\Phi_\alpha$ at each cusp throat, the direct ion and electron effusion fluxes are obtained from Eqs. (16) and (17). The characteristic cusp potential $\phi_0$, and hence $\Delta\phi$ and the effective ion barriers $\Phi_{\alpha,\rm eff}$, are determined self-consistently from the global ambipolarity condition derived in Section 2.2.1. The total ion-associated particle loss rate $F_{na}$ is then obtained from Eq. (12).

We next determine the field line that separates the adiabatic bulk
plasma ions from the interior ion non-adiabatic region. 
The radial extent of the ion non-adiabatic region will also be useful
for estimating the local plasma density gradient, being of importance
for calculating $\tau_{\rm class}$ and $\tau_{\rm turb}$.

In Appendix B we define the boundary of the non-adiabatic region by $|\psi|=\psi_P$. On the $z>0$ branch this is the flux surface $\psi=\psi_P$, whose point $P$ closest to the origin satisfies
\begin{equation}
	\frac{r_{Li,P}}{L_B}=\epsilon_P \; ,
\end{equation}
where $r_{Li,P}$ is the ion Larmor radius at $P$, $L_B=B/|\nabla B|$ is the magnetic-field length scale and $\epsilon_P \approx 0.1-0.2$ marks the breakdown of magnetic moment conservation [11]. The corresponding boundary flux is
\begin{equation}
	\psi_P=\frac{2}{3\sqrt{3}} \sqrt{\frac{{R_r}}{B_{cusp}}} \big(\frac{m_iT_i}{e}\big)^{3/4} \frac{1}{\epsilon_P^{3/2}} \; ,
\end{equation}
where $B_{cusp}$ is the magnetic field at the line-cusp throat.
At the line cusp the boundary surface intersects $r=R_r$ at
$z=\delta_{L,na}/2$. Since $\psi=q_0r^2z$ and
$q_0\approx B_{cusp}/R_r$,
	\[
	\psi_P=\frac{1}{2}R_rB_{cusp}\delta_{L,na},
	\]
and hence
\begin{equation}
	\delta_{L,na} = \frac{2\psi_P}{R_rB_{cusp}}\; .
\end{equation}

The direct ion-effusion time $\tau_{na}$, including the ion non-adiabatic
geometry characterized by $\delta_{L,na}$ and $\delta_{p,na}$ and the ion
barrier of Eq.~(17), then follows from Eq.~(10) once $\phi_0$ is known. Under
strong plugging, $\tau_{na}$ must be supplemented by collisional replenishment
of the escaping ions, and $\phi_0$ is determined from global ambipolarity;
both are treated in the next Section.

\subsubsection{Collisional limit of the non-adiabatic loss rate}

For a positive barrier, Eqs.~(16) and (17) are fluxes of the Maxwellian tail above the barrier and presuppose that this tail is maintained at its Maxwellian level. In a static field the total energy $\tfrac{1}{2}mv^2+q\phi$ is conserved during an escape orbit. Non-adiabatic motion randomizes pitch angle on the energy shell but cannot lift a particle over an electrostatic barrier if it lacks sufficient energy. When no positive ion barrier is present, the ion loss is the free geometrical effusion described by Eqs. (10) and (15), whereas with strong ion plugging, the tail above the barrier drains rapidly and must be replenished by collisions.

The two steps act in series. Writing $\tau_{na}$ for the confinement time of Eq. (10), using the Boltzmann reduction through Eq. (17), the total confinement time of the \textit{non-adiabatic ions} can be written
\begin{equation}
	\tau_{na}^{tot}=\tau_{na}+\tau_{na}^{coll}=\tau_{na}+G_i\tau_{ii}\left[\exp\left(\frac{\max(\Phi_{\rm eff},0)}{T_i}\right)-1\right] \; .
\end{equation}
Here $\Phi_{\rm eff}=\min_{\alpha,k}\Phi_{\alpha,\rm eff}^{k}$ is the lowest ion barrier among the throats. For a common applied potential at all throats, $\Phi_{\rm eff}$ is that common barrier. 

We may motivate Eq. (24) as follows. The $\tau_{na}$ term already contains a Boltzmann factor through Eq. (17), as it should. The second right hand term, modelling collisional replenishment, has the correct features of including the Boltzmann factor, being proportional to $\tau_{ii}$ and tending to zero for vanishing $\Phi_{\text{eff}}$. The algebraic factor $G_i$ describes collisional energy diffusion across the ion barrier and is discussed below. No magnetic loss-cone factor enters this replenishment term because the ions are non-adiabatic in this region. In the strongly plugged limit, where the replenishment term dominates, comparison with Eq. (9) gives

\begin{equation}
	\frac{\tau_{Coul}}{\tau_{na}^{tot}}\approx\frac{1}{G_i}
	\frac{\sqrt{\pi}}{2}\frac{R_M+1}{R_M}\ln(2R_M+2)
	\frac{\Phi_{\rm eff}}{T_i} \; .
\end{equation}
For $R_M = 5$ the Pastukhov--Cohen prefactor is 2.64, so that, for $G_i$ of
order unity, ions in the non-adiabatic region are lost considerably faster
than plugged bulk ions. Whether this channel limits the global confinement
depends, however, on how rapidly it is fed by transport from the bulk. In the strongly
plugged example of Table~1 the inflow is slow,
$\tau_{\rm tr} \gg \tau_{\rm Coul}$, and $\tau_{\rm cusp}$ is primarily set by the
magnetized bulk channels.

The same collisional-replenishment argument applies to the \textit{non-adiabatic electron} subregion. We therefore write 
\begin{equation}
\tau_{na,e}^{tot}= \tau_{na,e}+\tau_{na,e}^{coll}=\tau_{na,e}+G_e\tau_{ee}\left[\exp\left(\frac{\Delta\phi}{T_e}\right)-1\right] .
\end{equation}
Here $\tau_{na,e}$ already contains the electron Boltzmann factor through Eq. (16). 

The factors $G_i$ and $G_e$ contain the algebraic corrections that would
result from a detailed Fokker-Planck treatment of collisional energy
diffusion across the respective potential barriers. 

In the simplest two-population estimate, we approximate the number
of particles above the barrier $U_s$ by $N_> = N\exp(-U_s/T_s)$,
where $N$ is the total number of particles. The number below the
barrier is then $N_< = N - N_>$. If
the escaping tail is restored on the characteristic collision time
$\tau_{ss}$, particles are lost at the rate $N_>/\tau_{ss}$, and the confined
population is depleted on the time
$\tau_{ss}N_</N_> = \tau_{ss}[\exp(U_s/T_s) - 1]$, that is $G_s = 1$.
We therefore use $G_i = G_e = 1$ as the lowest-order estimate. 

The value of $G_s$ may, however, differ appreciably from unity since the Pastukhov-Cohen result of Eq.~(9) contains an additional factor $U_s/T_s$. If a similar factor
applied here, $G_i \approx \Phi_{\rm eff}/T_i$ and the ratio in Eq.~(25)
would reduce to the Pastukhov-Cohen prefactor alone, $\approx 2.64$ for
$R_M = 5$. A quantitative determination of $G_i$ and $G_e$ requires a
Fokker--Planck calculation, which is beyond the scope of the present work. In the plugged case the results depend mainly on $G_i$; $G_e$ enters only
through the small non-adiabatic electron channel and has little influence.

Let
\begin{equation}
	\epsilon_e\equiv\frac{V_{na,e}}{V_{na}}
\end{equation}
denote the fraction of the ion non-adiabatic volume in which the electrons are also non-adiabatic. Its geometrical scaling is derived in Appendix B. Since a fraction $f$ of the plasma inventory occupies the ion non-adiabatic region, the fraction of all electrons that is genuinely non-adiabatic is approximated by $f\epsilon_e$; the remaining fraction $1-f\epsilon_e$ is thus magnetized.

\textit{Global ambipolarity}, in analogy with Eq. (3), requires equality of the total ion and electron loss rates per particle,
\begin{equation}
	\frac{1-f}{\tau_{Coul}(\Phi_{\rm eff})}+\frac{f}{\tau_{na}^{tot}}
	=
	\frac{1-f\epsilon_e}{\tau_{eP}(\Delta\phi)}
	+\frac{f\epsilon_e}{\tau_{na,e}^{tot}} .
\end{equation}
The first electron term includes both the bulk electrons and the electrons that remain magnetized within most of the ion non-adiabatic region.

The potentials are related by
\begin{equation}
	\Phi_{\rm eff}=\Phi_\alpha-\phi_0,\qquad
	\Delta\phi=\phi_0-\phi_W .
\end{equation}
For a common applied potential $\Phi$ at the relevant cusp throats,
\begin{equation}
	\Phi_{\rm eff}+\Delta\phi=\Phi-\phi_W .
\end{equation}
Together with the global ambipolarity condition Eq. (28), and assumed value for $\phi_W$, this determines $\phi_0$, or equivalently $\Delta\phi$ and $\Phi_{\rm eff}$, covering both cases of unplugged and plugged plasmas.

Finally, the overall cusp confinement time is given by
\begin{equation}
\frac{1}{\tau_{cusp}}=\frac{1-f}{\tau_{Coul}}+\frac{f}{\tau_{na}^{tot}}
=\frac{1-f\epsilon_e}{\tau_{eP}}+\frac{f\epsilon_e}{\tau_{na,e}^{tot}} .
\end{equation}

\subsection{$\tau_{class}$}

There are two primary processes for transporting plasma to the non-adiabatic cusp zone; classical diffusion and turbulent diffusion. Whereas analytical relations for classical diffusion can be straightforwardly obtained, turbulent diffusion is complex and usually requires numerical modelling. We will focus on classical diffusion here and develop an approximate analytical turbulent diffusion model in the next section.

Except for very low plasma temperatures, the bulk plasma can be assumed to be fully ionized and magnetized, as discussed in the Introduction. Also, we will use results for bulk plasma transport in cylindrical geometry, which should be a reasonable approximation as seen from Figure 1. For details of this Section, see Appendix C.

We denote the effective outer radius of the bulk plasma by $a$. This radius does not coincide with the geometrical line-cusp scale $R_r$, defined as the radial distance from the magnetic null to the line-cusp throat. We therefore write $a=\rho R_r$, where $0<\rho < 1$ is a dimensionless factor. In the numerical examples we use $\rho=0.5$ as a representative value. This should be regarded as a reduced-model geometrical assumption rather than as a sharply defined plasma boundary.

The confinement time for particle diffusion perpendicular to a magnetic field in cylinder geometry $(r,\theta,z)$ is typically written [2,3] 
\begin{equation}
	\tau_\perp = \frac{L^2}{5.8D_\perp} \; .
\end{equation}
where $L$ denotes the thickness of the plasma transport layer. Due to the existence of the non-adiabatic inner region, the diffusive plasma layer in the cusp extends from the non-adiabatic region boundary at $r \approx d_P$ (see Appendix B) to the plasma boundary at $r=a$. Thus we set $L = \Delta r = a-d_P=\rho R_r-d_P$. Radial plasma diffusion in a magnetized plasma is intrinsically ambipolar and due to resistivity, that is electron-ion collisions. The diffusion coefficient can be written [5], taking into account radial dependence only:
\begin{equation}
	D_\perp(r) = \frac {r_{Le}^2} {\tau_{ei}} \big (1+\frac {T_i}{T_e} \big ) \; .
\end{equation} 
Here $r_{Le}=m_ev_{\perp e}/(eB(r))$ is the local electron Larmor radius, and the electron-ion collision time is
\begin{equation}
	\tau_{ei} = 3.3 \cdot 10^{11} \frac {T_e^{3/2}}{n \ln \Lambda} \; .
\end{equation} 

We now calculate (see Appendix C) an estimate of the cusp bulk plasma classical diffusion time from Eq. (33), after having averaged $D_\perp(r)$ over $\Delta r$;
\begin{equation}
	\tau_{class} = \frac{(\Delta r)^2}{5.8 \langle D_\perp \rangle} \approx \frac{1-\delta}{17}\frac{a^2}{r_{Lea}^2} (1+\frac{T_i}{T_e})^{-1} \tau_{ei}  \; .
\end{equation} 
The electron Larmor radius at the outer bulk-plasma boundary $a$ is denoted by $r_{Lea}$ and $\delta\equiv d_P/a=d_P/(\rho R_r)$. Within the local linear cusp-field model, the magnetic field at this boundary is $B_a\approx(a/R_r)B_{cusp}=\rho B_{cusp}$. Thus, for the value $\rho=0.5$, $B_a\approx B_{cusp}/2$.

It is seen from Eq.(35) that classical diffusion is far too slow to account for the observed transport of cusps; the dominant contribution is the fluctuation-driven turbulent diffusion treated next.

\subsection{$\tau_{turb}$}
Due to the high particle loss rate in the non-adiabatic region, a hollow pressure profile is expected, with an outwardly directed pressure gradient. This configuration is interchange unstable, with resulting strong turbulence and fast inward particle transport, on a much shorter time scale than that of classical diffusion. We will here approximate turbulent diffusion using two analytical models. The first builds on quasilinear and phase-mixing theory for nonlinear saturation of the fluctuations. The second is Bohm diffusion. 

\subsubsection{Quasi-linear phase-mixing model}
Employing the continuity equation and Fick's law of diffusion, a quasilinear analysis of fluctuation driven particle diffusion [4,7] results in the following expression for the spatially dependent quasilinear diffusion coefficient;
\begin{equation}
	D_{quasi}(r) = \sum_{m,k} \gamma_{mk} \frac{|\tilde{n}_{mk}|^2}{|\nabla\langle n \rangle |^2} \frac{1}{1+\beta_{mk}}\; .
\end{equation}
A few clarifications are in order. The plasma density is separated into a time-averaged and a fluctuating part; $n=\langle n \rangle + \tilde{n} =\langle n \rangle + \sum_{mk}\tilde{n}_{mk}$. Fluctuating density perturbations are Fourier decomposed into cylindrical azimuthal and axial modes; $\tilde{n}_{mk} \propto e^{i(m\theta+kz-\omega_{mk}t)}$, with $\text{Im}({\omega_{mk}})=\gamma_{mk}$, the mode growth rate. The term $\beta_{mk}$ is negligible for near incompressible fluctuations, which case we will assume here.

Since every term in the sum of Eq. (36) is non-negative, retaining only the dominant mode yields a lower bound $D_q < D_{quasi}$;

\begin{equation}
	D_{q} \approx \max_{m,k} \bigg( \gamma_{mk} \frac{|\tilde{n}_{mk}|^2}{|\nabla\langle n \rangle |^2} \bigg) \equiv \gamma \frac{|\tilde{n}|^2}{|\nabla\langle n \rangle |^2} \; .
\end{equation}
We now employ this value in Eq. (32), again assuming validity of the cylindrical approximation, for the region $L=\Delta r$, so that
\begin{equation}
	\tau_q \approx \frac{(\Delta r)^2}{5.8D_q} \; .
\end{equation}

Next we estimate the linear growth rate $\gamma$ for the cusp interchange
modes, localized to the hollow density region. In the simplest treatment,
the interchange instability growth rate, due to the inverted density gradient in the curved cusp field, is similar to the Rayleigh--Taylor instability, with gravitational acceleration
$g$ exchanged for the plasma acceleration along curved field lines $c_s^2/R_c$,
where $c_s = \sqrt{e(T_e + 3T_i)/m_i}$ is the sound velocity (for isothermal electrons and one-dimensional, adiabatic ions) and $R_c$ is the magnetic field curvature radius [5,6]. For near incompressible motion, the Rayleigh--Taylor growth rate is given by $\gamma^2 \approx g/L_n$, where $L_n$ is a characteristic average density gradient scale length, thus yielding
\begin{equation}
	\gamma = \gamma_0 \approx \frac{c_s}{\sqrt{R_c L_n}} .
\end{equation}

It is of interest to estimate an appropriate curvature radius. It can be shown
that, in the local cusp field, the curvature radius of the boundary flux
surface $\psi = \psi_P$ at the point $P$ closest to the origin is exactly
$d_P$. Flute-like interchange modes ($k_\parallel \approx 0$) respond,
however, to the field-line averaged curvature, which is reduced by the
nearly straight sections towards the throats. We therefore write
$R_c = c_R\, d_P$, where the field-line average gives $c_R \approx 3$--$5$
for the parameters of Table~1. Since $R_c$ then scales with $d_P$, the
curvature drive is evaluated consistently with the other local quantities
of the turbulence model, all taken near $P$. Although a smaller $R_c$
increases the growth rate $\gamma_0$, it reduces the fluctuation level
more strongly, so that $D_q \propto R_c^{1/2}$ (see Section~2.4.5). As
Eq.~(37) already represents a lower bound on $D_{\mathrm{quasi}}$, an
underestimate of $R_c$ should be avoided. In the numerical examples we
therefore use $c_R = 5$.

For the density dependent factor in Eq. (36) we may use the mixing-length estimate
\begin{equation}
\frac{|\tilde{n}|}{\lambda} \approx |\nabla \langle n \rangle| \approx \frac{\langle n \rangle}{L_n} \; ,
\end{equation}
where it is assumed that the interchange driven turbulence saturates when the perturbation density gradient and the background density gradient become comparable in magnitude [4]. Since the fluctuation level $|\tilde{n}|/\langle n \rangle$ can be experimentally obtained, it is often practical to use the estimate $\lambda \approx (|\tilde{n}|/ \langle n \rangle)L_n$. The length $\lambda$ should thus be identified with the perturbation gradient length $1/k_\perp$ (not the wavelength). 

We now need to calculate the background density gradient $L_n$,
located between the bulk plasma and the ion non-adiabatic region.
For this purpose, only the ratio between the total cusp plasma volume
and the ion non-adiabatic volume is required.

In accordance with the cylindrical approximation used for the
radial bulk-plasma transport, we introduce an effective axial length
$L_{\rm eff}$ by representing the ion non-adiabatic volume by an equivalent cylinder of radius $d_P$;
\begin{equation}
	V_{na}=\pi d_P^2 L_{\rm eff}.
\end{equation}
Using the same effective axial length for the complete cusp plasma,
with outer plasma radius $a=\rho R_r$, gives
\begin{equation}
	V_{\rm cusp}\approx\pi a^2L_{\rm eff},
	\qquad
	\frac{V_{\rm cusp}}{V_{na}}
	\approx
	\left(\frac{a}{d_P}\right)^2
	=\left(\frac{\rho R_r}{d_P}\right)^2.
\end{equation}

This construction is used only for the density-gradient closure; the
non-adiabatic volume $V_{na}$ itself remains that obtained from the
non-adiabatic flux-surface geometry of Eq.~(11). The equivalent cylinder
has no direct geometrical counterpart. It is a reduced one-dimensional representation in which the radial
coordinate acts essentially as a flux-surface label, chosen to retain the
correct volumes and characteristic length scales rather than the geometry
itself. As seen in Figure~1, the ion
non-adiabatic region $|\psi| \le \psi_P$ is cross-shaped: a central core
of extent $\sim d_P$ around the magnetic null, a thin sheet near $z = 0$
extending to the line cusp, and thin tubes along the symmetry axis
extending to the point cusps, of local radius
$r_b(z) = R_r[\delta_{L,na}/(2|z|)]^{1/2}$, given by Eq.~(A23). The gradient layer
surrounding this region has the characteristic length scale $d_P$ only in
the core near $P$, which is also where the field strength along each flux
surface is lowest. The cylinder of radius $d_P$ and length
$L_{\mathrm{eff}}$ is thus a volume-equivalent representation, used to
relate regional particle inventories to characteristic densities and to
define the transport distance $\Delta r$, whereas local quantities
entering the turbulence model are evaluated near $P$. For the fusion
parameters of Table~1, $L_{\mathrm{eff}} \approx 2.5$~m.

The corresponding particle inventories are
\begin{equation}
	N_b=2n(V_{\rm cusp}-V_{na}),
	\qquad
	N_{na}=2n_{na}V_{na}.
	\end{equation}
	The stationary balance of Eq. (4) then gives
	\begin{equation}
	x\equiv\frac{n_{na}}{n}
	=
	\left[
	{\left(\frac{\rho R_r}{d_P}\right)^2-1}
	\right]
	\frac{\tau_{na}^{tot}}{\tau_{tr}}
	=
	\left[
	{\left(\frac{\rho R_r}{d_P}\right)^2-1}
	\right]
	\frac{f}{1-f}.
\end{equation}

We approximate the density gradient across the inner hollow region by
\begin{equation}
	\frac{1}{L_n}
	=
	\frac{n-n_{na}}{nd_P}
	=
	\frac{1-x}{d_P}.
\end{equation}
It is useful to introduce the dimensionless gradient factor
\begin{equation}
	g_n\equiv\max(1-x,0),
\end{equation}
so that, for a hollow density profile,
\begin{equation}
	L_n=\frac{d_P}{g_n}.
\end{equation}
The limit $g_n=1$ corresponds to the approximation
$n_{na}\ll n$ and $L_n=d_P$, whereas $g_n\rightarrow0$ corresponds
to a flattening of the density profile. If $n_{na}\geq n$, the
hollow-profile interchange drive considered here disappears; we then
set $g_n=0$ rather than continuing the model to a negative density
gradient. Equation~(45) also explains the density factor in Eq.~(6).
At a given diffusivity the inward diffusive flux is proportional
to the density gradient, estimated here as $(n-n_{na})/d_P$.
For a depleted inner region the corresponding estimate is $n/d_P$.
At the same diffusivity and geometry, the ratio of these fluxes
is therefore $(n-n_{na})/n=g_n$. We use this ratio to scale the
classical and turbulent transfer rates in Eq.~(6).

For turbulent diffusion the profile enters in two places:
the density difference drives the flux, while the gradient length
$L_n=d_P/g_n$ also affects the turbulence and hence
$\tau_{\rm turb}$. Combining Eqs.~(6) and (44) gives
\begin{equation}
  \begin{aligned}
    x &=
    \left[\left(\frac{a}{d_P}\right)^2-1\right]
    \frac{\tau_{na}^{tot}}{\tau_{\rm tr}(g_n)},\\
    \frac{1}{\tau_{\rm tr}(g_n)}
    &\approx g_n\left(
      \frac{1}{\tau_{\rm class}}
      +\frac{1}{\tau_{\rm turb}(g_n)}
    \right).
  \end{aligned}
\end{equation}
The density balance and the global ambipolarity condition are
solved simultaneously.

\subsubsection{$\textbf{E} \times \textbf{B}$ shear stabilization}

To account for the effect of the radial electrostatic field on the turbulent
transport, we use a simple local estimate in the
hollow density layer just outside the non-adiabatic boundary at $r = d_P$. The
purpose is not to construct a self-consistent electrostatic solution, but
rather to introduce a representative $\textbf{E} \times \textbf{B}$ shear in a form
directly usable in the reduced turbulent transport model. It should be noted that a constant, radial electric field does not directly influence radial particle transport, since it merely causes an azimuthal $\textbf{E} \times \textbf{B}$ drift. Shear requires a radial electric field variation.

In the hollow layer $d_P \le r \le d_P + \ell_h$, we assume a simple parabolic
radial potential profile,
\begin{equation}
	\phi(r) = \phi_d + \Delta\phi_r \left(\frac{r-d_P}{\ell_h}\right)^{2},
\end{equation}

Here $\phi_d=\phi(d_P)$ and $\Delta\phi_r$ is the radial potential
variation across the layer extending outwards from $r=d_P$.
For a hollow profile, $0<g_n\leq 1$, so $L_n=d_P/g_n\geq d_P$.
We take the layer width to be $L_n$, limited by the available
radial distance $\Delta r=a-d_P$. Thus
\[
  \ell_h=\min(L_n,\Delta r).
\]
This estimate assumes that the radial potential varies on the
density-gradient scale up to the available width $\Delta r$;
a more localised potential variation would produce stronger shear. The corresponding radial electric field is
\begin{equation}
	E_r(r) = -\frac{d\phi}{dr} = -\frac{2\Delta\phi_r}{\ell_h^{2}}\,(r-d_P).
\end{equation}
We parameterize the radial potential as
\begin{equation}
	\Delta\phi_r \approx \xi_\phi T_e,
%	\qquad 0.5 \lesssim |\xi_\phi| \lesssim 5.
\end{equation}
where a typical interval for laboratory plasmas is $0.5 \lesssim |\xi_\phi| \lesssim 5$.
The scale $\Delta\phi_r \sim T_e$ is motivated on several grounds. First, $T_e$ is the natural potential scale in a
magnetized plasma, set by the electron response to any charge separation.
Second, the Boltzmann relation holds only along field lines, so that a
radial potential variation arises from different ambipolar potentials on
neighbouring flux surfaces. If each flux surface balanced its own losses,
the electron Pastukhov--Cohen time of Eq.~(18), which depends essentially
on $\exp(\Delta\phi/T_e)$, would equal the local ion confinement time, giving
$\Delta\phi/T_e \approx \ln(\tau_{\mathrm{ion}}/\tau_{ee})$ up to slowly
varying logarithmic terms. The potentials of the inner region
($\tau_{\mathrm{ion}} = \tau_{na}$) and of the bulk
($\tau_{\mathrm{ion}} = \tau_{\mathrm{Coul}}$) would then differ, the bulk potential being the higher, by approximately $T_e \ln(\tau_{\mathrm{Coul}}/\tau_{na})$, that is by several
$T_e$ in the unplugged fusion case of Table~1. This local estimate assumes that each flux surface is individually
ambipolar. The global ambipolarity assumed in this analysis requires radial
currents, through the plasma or via conducting end walls, which tend to
equalize the potentials of neighbouring flux surfaces. The actual radial
potential variation is therefore expected to be somewhat smaller. Third, probe measurements in multi-cusp and
related geometries (see Patel et al.~[8]) consistently
report potential variations across gradient regions of order $T_e$. 

In the absence of shear, the quasi-linear diffusivity is
\begin{equation}
D_q \approx \gamma_0 \lambda^{2}
     = \frac{c_s \lambda^{2}}{\sqrt{R_c L_n}},
\end{equation}
where we have employed Eqs. (37), (39) and (40).

We define the shearing rate as the magnitude of the radial
derivative of the local $\mathbf{E}\times\mathbf{B}$ drift,
\begin{equation}
  \omega_E \approx
  \left|\frac{d}{dr}\left(\frac{E_r}{B}\right)\right|.
\end{equation}
We evaluate this derivative at the inner edge of the layer,
where $B=B_P$. Here $B_P=(B_{\rm cusp}/R_r)\sqrt{r_P^2+4z_P^2}$ is the
magnetic field strength at $P$, from Eq.~(B1). Since $E_r(d_P)=0$ by Eq.~(50), the term
proportional to $dB/dr$ vanishes there, giving
\begin{equation}
  \omega_E
  \approx \frac{1}{B_P}
           \left|\frac{dE_r}{dr}\right|_{r=d_P}
  \approx \frac{2|\Delta\phi_r|}{B_P\ell_h^2}
  \approx \frac{2|\xi_\phi|T_e}{B_P\ell_h^2} \; .
\end{equation}

To model a shear-corrected turbulent diffusivity, we adopt a simple
heuristic decorrelation model. In quasi-linear form, the radial particle
diffusivity may be written as a time integral over the turbulent velocity
autocorrelation (the Taylor, or Green-Kubo, relation);
\begin{equation}
D_{\mathrm{turb}} = \int_0^\infty \langle \tilde v_r(\tau)\,\tilde v_r(0)\rangle\,\mathrm{d}\tau ,
\end{equation}
where $\tau$ is the time lag and $\langle\cdot\rangle$ denotes, as in
Section~2.4.1, a time average. For stationary turbulence the autocorrelation depends on $\tau$
only, and the integral gives the asymptotic diffusivity for times much
longer than the correlation time.

For the case of vanishing shear, we assume that the correlation decays on
the characteristic interchange time scale $\gamma_0^{-1}$, so that
\begin{equation}
\langle \tilde v_r(\tau)\,\tilde v_r(0)\rangle \approx
\langle \tilde v_r^2\rangle\, e^{-\gamma_0 \tau}.
\end{equation}
Inserting this into Eq.~(55), and noting that at saturation the radial
displacement of a fluid element is of order $\lambda$ and grows at the
rate $\gamma_0$, so that $\tilde v_r \approx \gamma_0\lambda$, we obtain
\begin{equation}
D_q \approx \frac{\langle \tilde v_r^2\rangle}{\gamma_0} \approx \gamma_0\lambda^2 .
\end{equation}
This coincides with the quasi-linear estimate of Eq.~(52), and thus
carries the same order-unity uncertainty as the mixing-length estimate
(see Eq.~(40) and Section~2.4.4). The shear factor derived below is, however,
independent of this uncertainty, provided that
$\langle \tilde v_r^2\rangle$ is unaffected by the shear.

In the presence of sheared $\textbf{E}\times\textbf{B}$ flow,
turbulent eddies are continuously distorted and lose phase coherence. In
reduced form, this may be represented by introducing an oscillatory phase
factor in the correlation function,
\begin{equation}
\langle \tilde v_r(\tau)\,\tilde v_r(0)\rangle \approx
\langle \tilde v_r^2\rangle\, e^{-\gamma_0 \tau}\cos(\omega_E \tau),
\end{equation}
where $\omega_E$ is the local $\textbf{E}\times\textbf{B}$ shearing
rate. The resulting diffusivity is then estimated as
\begin{equation}
D_{\mathrm{turb}} \approx \langle \tilde v_r^2\rangle
\int_0^\infty e^{-\gamma_0 \tau}\cos(\omega_E \tau)\,\mathrm{d}\tau
= \langle \tilde v_r^2\rangle\,\frac{\gamma_0}{\gamma_0^2+\omega_E^2} .
\end{equation}

Using the unsheared relation
$D_q \approx \langle \tilde v_r^2\rangle / \gamma_0$, one obtains
\begin{equation}
	D_{\mathrm{turb}} \approx \frac{D_q}{1 + (\omega_E/\gamma_0)^{2}}.
\end{equation}

Thus, $\textbf{E}\times\textbf{B}$ shear reduces turbulent
transport by a factor $1/[1+(\omega_E/\gamma_0)^2]$.
This form has the correct limiting behaviour: for weak
shear, $\omega_E \ll \gamma_0$, one recovers $D_{\mathrm{turb}} \approx D_q$,
while for strong shear, $\omega_E \gg \gamma_0$, the transport is reduced as
$D_{\mathrm{turb}} \approx D_q (\gamma_0/\omega_E)^{2}$.

The reduced closure is consistent with the general shear-decorrelation
picture developed for sheared $\textbf{E} \times \textbf{B}$ flows, where differential advection
distorts turbulent eddies and reduces the radial turbulent flux [9,10].

The characteristic time for turbulent diffusion across
$\Delta r=a-d_P$ follows from Eq.~(32);
\begin{equation}
	\tau_{\mathrm{turb}} \approx \frac{(\Delta r)^{2}}{5.8 \, D_{\mathrm{turb}}} \; .
\end{equation}
The layer width $\ell_h$ determines the local shear, while
$\Delta r=a-d_P$ is the distance used to evaluate $\tau_{\rm turb}$. The
parameter $\xi_\phi$ represents the strength of the cusp-related radial
potential variation. For $\xi_\phi \to 0$, one recovers the
electrostatic-field-free limit. 

\subsubsection{Quasilinear turbulence scaling}
The mixing-length estimate (40) gives $\lambda \approx (|\tilde n|/\langle n\rangle)L_n$.
From equations~(B8), (B12) and (B14) there obtains
\begin{equation}
 d_P=\sqrt{\frac{R_r}{B_{cusp}}}
 \left(\frac{m_iT_i}{e}\right)^{1/4}\epsilon_P^{-1/2}.
\end{equation}
Substituting this expression, $L_n=d_P/g_n$, $R_c=c_Rd_P$ and
$c_s=2\sqrt{eT_i/m_i}$ ($T_e=T_i$) into $D_q \approx \gamma_0\lambda^2$
gives, for $g_n>0$,
\begin{equation}
 D_q \approx
 \frac{2R_r^{1/2}}{g_n^{3/2}c_R^{1/2}\epsilon_P^{1/2}}
( \frac{e}{m_i})^{1/4}
(\frac{|\tilde n|}{\langle n\rangle})^2
\frac{T_i^{3/4}}{B_{cusp}^{1/2}} \; .
\end{equation}

The strongly hollow limit corresponds to $g_n=1$. Holding $R_c$ fixed instead of $c_R=R_c/d_P$ would give
$D_q\propto T_i^{7/8}/B_{\mathrm{cusp}}^{3/4}$ at fixed $g_n$
and relative fluctuation level. Eq. (63) may be used when the relative density fluctuation
level is known. 
We next estimate the fluctuation level theoretically.

\subsubsection{Theoretical estimate of the fluctuation level}

To estimate the relative fluctuation level in Eq.~(63), we use the
mixing-length relation (40), which gives
$|\tilde{n}|/\langle n\rangle \approx \lambda/L_n$.
The length $\lambda$ is the characteristic gradient length of the
saturated density perturbation. We now estimate it from the short-wavelength
stability boundary of the interchange mode.

Roberts and Taylor [15] derived a local dispersion relation for
small-amplitude perturbations of a plasma with a transverse density
gradient in a uniform gravitational field. They linearised the fluid
equations about equilibrium, retaining the leading finite ion Larmor radius correction to the ion pressure tensor. In our notation, their
ordering requires $k_\perp r_{Li,P}\ll 1$ and $r_{Li,P}/L_n\ll 1$.
In their Eq.~(11), the coefficient of the term
linear in frequency contains two contributions. The first arises from
ion gyroviscosity. The second enters through the generalised Ohm's law
and equals the transverse wavenumber times the ion gravitational drift
speed, $g\,r_{Li,P}/v_{Ti}$. In applying their result to the cusp, we
assume that the effective acceleration $c_s^2/R_c$ used in Eq.~(39)
also replaces $g$ in this drift term. Choosing the positive direction
of the transverse wavenumber $k_\perp$ such that the drift frequency is
positive, we obtain
\begin{equation}
  \begin{aligned}
    &\omega(\omega-\omega_D)+\gamma_0^2 = 0, \\
    &\omega_D =
    k_\perp r_{Li,P}
    \left(
      \frac{v_{Ti}}{2L_n}
      + \frac{c_s^2}{v_{Ti}R_c}
    \right),
    \qquad
    \gamma_0^2 = \frac{c_s^2}{R_c L_n}.
  \end{aligned}
  \label{eq:cusp-interchange-dispersion}
\end{equation}
Here $k_\perp$ is perpendicular to both the magnetic field and the
equilibrium density gradient. In the following we set the ion Larmor radius
$r_{Li,P}=m_i v_{Ti}/(eB_P)$, omitting the factor $\sqrt{2/3}$ retained in Appendix~B, and evaluate it at
the non-adiabatic boundary at $P$, with $v_{Ti}=\sqrt{2eT_i/m_i}$.
In this notation, the gyroviscous coefficient of Roberts and Taylor is
$\nu=r_{Li,P}v_{Ti}/4$. Their gyroviscous drift velocity $2\nu/L_n$
therefore gives the first contribution to $\omega_D$ in
Eq.~\eqref{eq:cusp-interchange-dispersion}.

On the unstable branch, the growth rate satisfies
$\gamma^2=\gamma_0^2-\omega_D^2/4$. The marginal wavenumber $k_c$
follows from $\omega_D(k_c)=2\gamma_0$, giving
\begin{equation}
  k_c =
  \frac{2c_s}{r_{Li,P}v_{Ti}}
  \sqrt{\frac{L_n}{R_c}}\,
  \left(
    \frac{1}{2}
    + \frac{c_s^2}{v_{Ti}^2}\frac{L_n}{R_c}
  \right)^{-1}.
  \label{eq:cusp-interchange-cutoff}
\end{equation}

To estimate the saturated fluctuation level at this short-wavelength cut-off, we take the characteristic perturbation gradient length to be of order $1/k_c=\lambda$. Equation~(40) then gives
\begin{equation}
  \frac{|\tilde{n}|}{\langle n\rangle}
  \approx \frac{1}{k_c L_n}
  =
  \frac{v_{Ti}}{2c_s}
  \frac{r_{Li,P}}{L_n}
  \sqrt{\frac{R_c}{L_n}}\,
  \left(
    \frac{1}{2}
    + \frac{c_s^2}{v_{Ti}^2}\frac{L_n}{R_c}
  \right).
  \label{eq:cusp-fluctuation-cutoff}
\end{equation}

At the prescribed adiabaticity threshold, Eq.~(B17) gives
\begin{equation}
  \frac{r_{Li,P}}{d_P}
  = \sqrt{\frac{2}{3}}\,\epsilon_P .
  \label{eq:cusp-larmor-threshold}
\end{equation}

For $T_e=T_i$, the sound speed used in Eq.~(39) satisfies
$c_s^2=2v_{Ti}^2$. Substitution of $R_c=c_R d_P$ and $L_n=d_P/g_n$
into Eq.~\eqref{eq:cusp-fluctuation-cutoff} then yields
\begin{equation}
  \frac{|\tilde{n}|}{\langle n\rangle}
  \approx
  \epsilon_P \sqrt{\frac{c_R}{12}}\,g_n^{1/2}
  \left(
    \frac{g_n}{2}+\frac{2}{c_R}
  \right).
  \label{eq:cusp-fluctuation-profile}
\end{equation}

The gyroviscous and curvature-drift contributions to this estimate vary
as $g_n^{3/2}$ and $g_n^{1/2}$, respectively. Thus the relative
fluctuation level decreases as the profile flattens, with the
curvature-drift term becoming dominant. 

\subsubsection{Turbulent diffusivity and characteristic time}
Substitution of Eq. (68) into Eq.~(63)
gives the unsheared diffusivity

\begin{equation}
	D_q \approx
	\frac{\epsilon_P^{3/2}c_R^{1/2}R_r^{1/2}} {6g_n^{1/2}}	
	(\frac{g_n}{2}+\frac{2}{c_R})^2	
	(\frac{e}{m_i})^{1/4}
	\frac{T_i^{3/4}}{B_{cusp}^{1/2}}
\end{equation}

At fixed $g_n$, Eq.~(69) retains the scaling
$D_q\propto T_i^{3/4}B_{\mathrm{cusp}}^{-1/2}$ of Eq. (63). For $T_e=T_i$,
Eq.~(65) gives
\[
  k_c r_{Li,P} = \frac{4\sqrt{2c_R g_n}}{4+c_R g_n}.
\]
This expression reaches its maximum value of $\sqrt{2}$ at
$c_R g_n=4$. When $k_c r_{Li,P}$ is of order unity, the predicted
cutoff lies outside the long-wavelength regime of Roberts and Taylor.
Using it to estimate the eddy scale and $D_q$ then amounts to an
extrapolation.

For $c_R g_n \ll 4$, the curvature-drift term dominates and $k_c \propto g_n^{1/2}$.
If the radial mixing length continues to scale as $\lambda \approx 1/k_c$, then
$\lambda^2 \propto g_n^{-1}$. Since $\gamma_0 \propto g_n^{1/2}$, the unsheared
diffusivity $D_q \approx \gamma_0\lambda^2$ increases as $g_n^{-1/2}$. At fixed density,
the particle flux nevertheless decreases as $D_q|\nabla n| \propto g_n^{1/2}$, since
$|\nabla n| = n/L_n \propto g_n$. This holds only as long as $\lambda \le r_P$, that is,
$k_c r_P \ge 1$; since $k_c r_P \propto g_n^{1/2}$, this condition fails for
sufficiently flat profiles (see below).

At the cutoff, the long-wavelength condition of Roberts and Taylor
requires $r_{Li,P}\ll 1/k_c$, while the local plane-wave
approximation in the cusp requires $1/k_c\ll r_P$.
As $1/k_c$ grows, the first condition becomes better satisfied
and the second more restrictive. Since $r_{Li,P}=\epsilon_P r_P$,
the available range is narrow for $\epsilon_P=0.1$.

For the self-consistent density profile, the azimuthal modes below
the local cutoff satisfy $1\leq m<k_c r_P$. If only a few modes
satisfy this condition, the mixing length inferred from the local
cutoff, and hence the estimated transport time, are uncertain.
The lowest mode ($m=1$) has an azimuthal gradient length $r_P$,
but its radial mixing length depends on its saturated amplitude.
If $k_c r_P\leq 1$, even this mode lies at or above the local
cutoff. Assessing interchange transport then requires consideration
of global modes in the cusp.

In the reduced model we instead set $\lambda = r_P$ for $k_c r_P < 1$, the gradient
length of the lowest azimuthal mode, so that $D_q \approx \gamma_0 r_P^2 \propto g_n^{1/2}$.
Since the saturated radial mixing length of this mode is uncertain, this gives an
upper estimate of $D_q$. This applies to cases with strong plugging, as in Table~1.

Using the unsheared diffusivity $D_q$ from Eq.~(69); $D_q \approx \gamma_0 r_P^2$
for $k_c r_P < 1$, we estimate the transport times without and with flow shear as
\begin{equation}
  \tau_q \approx \frac{(a-d_P)^2}{5.8D_q},
  \qquad
  \tau_{\mathrm{turb}} \approx
  \tau_q
  \left[1+\left(\frac{\omega_E}{\gamma_0}\right)^2\right].
  \label{eq:cusp-turbulent-transport-time}
\end{equation}

Here $\tau_q$ is the transport time obtained by setting $\omega_E=0$
at the same $g_n$. The ratio $\tau_{\rm turb}/\tau_q$ therefore
gives the increase in transport time due to shear at fixed density
profile. The diffusivity
entering the transport calculation is then
$D_{\mathrm{turb}}\approx D_q/[1+(\omega_E/\gamma_0)^2]$.
For fixed non-zero shear and $k_c r_P < 1$, the formal small-$g_n$ limit gives
$D_{\rm turb} \propto g_n^{3/2}$, since $D_q \propto g_n^{1/2}$ and $\gamma_0^2 \propto g_n$.
At $g_n=0$ the hollow-profile interchange drive vanishes.

\subsubsection{Bohm diffusion}
Turbulent, Bohm-like diffusion is defined by the diffusion coefficient
\begin{equation}
	D_{Bohm} = \alpha \frac {T_i}{B} \; ,
\end{equation}
with $\alpha=0.01-0.1$ (classically $\alpha = 1/16$, used here). 

The $B$-field entering both $r_{Li,P}$ in Eq.~(67) and the Bohm
diffusivity follows from Appendix~B. At $P$, Eq.~(B8) gives
$z_P=r_P/\sqrt{2}$, so the local cusp field in Eq.~(B9) reduces
to $B_P=\sqrt{3}\,B_{\mathrm{cusp}}r_P/R_r$. Combining Eq. (B14) and (62) there obtains
\[
  B = B_P =
  \left(\frac{2B_{\mathrm{cusp}}}{\epsilon_P R_r}\right)^{1/2}
  \left(\frac{m_i T_i}{e}\right)^{1/4} \; .
\]
Hence, at fixed geometry and $\epsilon_P$,
$D_{\mathrm{Bohm}}=\alpha T_i/B_P
\propto T_i^{3/4}B_{\mathrm{cusp}}^{-1/2}$. Thus the unsheared diffusivity in Eq.~(69) has the same explicit
temperature and field dependence as Bohm diffusion evaluated at $P$. At fixed $g_n$, $c_R$, $\epsilon_P$ and $T_e/T_i$, Eq.~(39) gives
$\gamma_0\propto v_{Ti}/d_P$, while Eqs.~(65) and (67) give
$\lambda\approx 1/k_c\propto d_P$. Thus
$D_q\approx\gamma_0\lambda^2\propto v_{Ti}d_P$.
Since $v_{Ti}^2=2eT_i/m_i$ and
$r_{Li,P}=\sqrt{2/3}\,m_i v_{Ti}/(eB_P)$, the Bohm diffusivity
can be written as
$D_{\mathrm{Bohm}}=\alpha T_i/B_P
=\alpha\sqrt{3/8}\,v_{Ti}r_{Li,P}$.
At fixed $\epsilon_P$, Eq.~(67) gives $r_{Li,P}\propto d_P$,
so both diffusivities scale as $v_{Ti}d_P$.

The corresponding
transport time is estimated as
\begin{equation}
  \tau_{\mathrm{Bohm}}
  \approx \frac{(\Delta r)^2}{5.8D_{\mathrm{Bohm}}}
  = \frac{(\Delta r)^2 B_P}{5.8\alpha T_i},
\end{equation}
with $\Delta r\approx a-d_P$.

\section{Numerical examples}

Three numerical examples for a D plasma are given in Table 1, the first for a laboratory experiment, the second for fusion relevant parameters and the third for the same fusion plasma with a positive external ion-plugging potential $\Phi$ applied. This potential is taken equal at all throats.

We use $c_R=5$ for all three cases. For each case the global
ambipolarity condition and the density balance are solved
simultaneously. The resulting density profile determines both
the fractional density difference $g_n$ driving the inward flux
and the width $\ell_h=\min(L_n,a-d_P)$ used to evaluate the
local shear.

The same global ambipolarity condition is used in all three examples. For the laboratory case the self-consistent solution gives $\Delta\phi/T_e=3.20$ and $\Phi_{\rm eff}/T_i=-3.20$, so that no positive ion barrier is present. The ion non-adiabatic confinement time is $\tau_{na}=0.164$~ms and $\tau_{na}^{tot}=\tau_{na}$. The bulk-ion confinement time is $\tau_{Coul}=0.277$~ms, and the global confinement time is $\tau_{cusp}=0.261$~ms.

Note that for the cases in the two first columns, $\Phi_{\text{eff}}$ is negative,
that is the potential accelerates ions outward rather than retarding them. The
ion flux is then free, $\max(\Phi_{\text{eff}},0)=0$, and the
collisional term of $\tau_{na}^{tot}$ vanishes, since with no barrier there is no
depleted tail to be refilled, and the loss is purely geometrical effusion.
Thus $\tau_{na}^{tot}=\tau_{na}$ in these columns.

For the unplugged fusion case the self-consistent solution is $\Delta\phi/T_e=2.38$ and $\Phi_{\rm eff}/T_i=-2.38$. Here $\tau_{na}=0.433$~ms, $\tau_{tr}\approx\tau_{turb}/g_n=26.7$~ms with $g_n=0.0241$, and $\tau_{Coul}=61.4$~ms. The global confinement time is $\tau_{cusp}=18.9$~ms.

\begin{table}[htbp]
\centering
\small
\caption{Biconic cusp confinement times (in ms), D-plasma}
%The width $\ell_h=\min(L_n,\Delta r)$ is evaluated at the
%self-consistent density profile. The two values of $\tau_{\rm turb}$
%in each column refer to the same $g_n$. In the plugged fusion case,
%$k_c r_P<1$, and the turbulent transport estimate is a formal
%extrapolation of the local model.}
%\label{tab:cusp-confinement}
\begin{tabular}{lccc}
\toprule
 & Lab plasma & Fusion plasma & Fusion plasma, plugged \\
\midrule
$R_r$ & $0.5$ m & $5.0$ m & $5.0$ m \\
$R_z$ & $0.5$ m & $5.0$ m & $5.0$ m \\
$R_c$ & $0.425$ m & $1.60$ m & $1.60$ m \\
$\rho$ & $0.5$ & $0.5$ & $0.5$ \\
$a$ & $0.25$ m & $2.5$ m & $2.5$ m \\
$d_P$ & $0.0850$ m & $0.320$ m & $0.320$ m \\
$n_{na}/n$ & $0.763$ & $0.976$ & $1-2.57\cdot10^{-5}$ \\
$g_n$ & $0.237$ & $0.0241$ & $2.57 \cdot10^{-5}$ \\
$L_n$ & $0.358$ m & $13.3$ m & $1.24\cdot10^{4}$ m \\
$R_M$ & $5$ & $5$ & $5$ \\
$T_e$ & $100$ eV & $20$ keV & $20$ keV \\
$T_i$ & $100$ eV & $20$ keV & $20$ keV \\
$n$ & $10^{19}\,\mathrm{m}^{-3}$ & $10^{20}\,\mathrm{m}^{-3}$
    & $10^{20}\,\mathrm{m}^{-3}$ \\
$B_{\rm cusp}$ & $1$ T & $10$ T & $10$ T \\
$\chi$ & $2.0$ & $2.0$ & $2.0$ \\
$\xi_\phi$ & $1.0$ & $1.0$ & $1.0$ \\
$\ell_h$ & $0.165$ m & $2.18$ m & $2.18$ m \\
$\epsilon_P$ & $0.1$ & $0.1$ & $0.1$ \\
$\Phi/T_e$ & $0$ & $0$ & $10$ \\
$\phi_W/T_e$ & $0$ & $0$ & $0$ \\
$\Delta\phi/T_e$ & $3.20$ & $2.38$ & $7.04$ \\
$\Phi_{\rm eff}/T_i$ & $-3.20$ & $-2.38$ & $2.96$ \\
$|\tilde n|/\langle n\rangle$
    & $0.0163$ & $4.13\cdot10^{-3}$ & $2.10\cdot10^{-5}$ \\
$\epsilon_e$
    & $3.92\cdot10^{-3}$ & $3.40\cdot10^{-3}$ & $3.40\cdot10^{-3}$ \\
$f$ & $0.0906$ & $0.0160$ & $0.0163$ \\
\midrule
$\tau_{\rm Coul}$ & $0.277$ & $61.4$ & $6.61\cdot10^3$ \\
$\tau_{na}$ & $0.164$ & $0.433$ & $8.35$ \\
$\tau_{na}^{\rm tot}$ & $0.164$ & $0.433$ & $810$ \\
$\tau_{eP}$ & $0.261$ & $18.9$ & $5.92\cdot10^3$ \\
$\tau_{na,e}^{\rm tot}$ & $1.00$ & $5.75$ & $660$ \\
$\tau_{\rm class}$
    & $5.80\cdot 10^2$ & $8.48\cdot 10^6$ & $8.48\cdot 10^6$ \\
$\tau_{\rm turb}(\omega_E=0)$ & $0.388$ & $0.643$ & $0.866$ \\
$\tau_{\rm turb}$ & $0.391$ & $0.643$ & $1.25$ \\
$\tau_{\rm tr}$ & $1.64$ & $26.7$ & $4.88\cdot 10^4$ \\
$\tau_{\rm Bohm}$ & $0.181$ & $0.593$ & $0.593$ \\
$\boldsymbol{\tau}_{\rm cusp}$ & $\mathbf{0.261}$ & $\mathbf{18.9}$ & $\mathbf{5.92\cdot 10^3}$ \\
$\tau_{\rm ion\,transit}$ & $0.00361$ & $0.00255$ & $0.00255$ \\
\bottomrule
\end{tabular}
\end{table}

For the plugged fusion case, taking a common applied potential $\Phi/T_e=10$ and $\phi_W=0$, the simultaneous solution of the potential relations, global ambipolarity and density-gradient closure gives
\begin{equation*}
\frac{\Delta\phi}{T_e}=7.04,\qquad
\frac{\Phi_{\rm eff}}{T_i}=2.96.
\end{equation*}
The direct ion effusion time is $\tau_{na}=8.35$~ms. Collisional replenishment increases the total non-adiabatic ion confinement time to $\tau_{na}^{tot}=0.810$~s for $G_i=1$. The magnetized-electron Pastukhov time is $\tau_{eP}=5.92$~s. The genuinely non-adiabatic electron region features $\epsilon_e=3.4\cdot10^{-3}$ and $\tau_{na,e}^{tot}=0.660$~s for $G_e=1$, but its direct contribution to the total electron loss is negligible: only the fraction $f\epsilon_e\approx5.5\cdot10^{-5}$ of the electrons belongs to this region. The bulk-ion confinement time is $\tau_{Coul}=6.61$~s. In this case $g_n = 2.57\cdot10^{-5}$, so that $k_c r_P \approx 0.16 < 1$ and the
mixing length is limited to $\lambda = r_P$ (see Section~2.4.5). The turbulent transport
time is $\tau_{\rm turb} = 1.25$~ms, of which shear accounts for a factor 1.44
($\omega_E/\gamma_0 \approx 0.67$). The transport time is $\tau_{tr} = 48.8$~s and
$f = 0.0163$, while $n_{na}/n = 1 - 2.57\cdot10^{-5}$.

The resulting global confinement time is
\begin{equation*}
\tau_{cusp}=5.92~\mathrm{s}.
\end{equation*}

Thus the plugged solution has an almost flat density profile and strongly reduced turbulent inflow. The global confinement is set mainly by the magnetized bulk-electron and bulk-ion channels, whose confinement times are comparable, rather than by direct loss from the non-adiabatic region.
Compared with the unplugged case, $\tau_{\rm turb}$ increases by a factor of about two,
whereas $g_n$ decreases by a factor of about 940; the reduced inflow is thus mainly
due to the flattened profile.

The particle fraction $f = N_{\mathrm{na}}/N$ in Table~1 should not be interpreted as a measure of the importance of the ion non-adiabatic loss channel. It is an inventory fraction, whereas the corresponding contribution to the global ion loss rate is $f/\tau_{\mathrm{na}}^{\mathrm{tot}}$. A small inventory may therefore give a substantial loss rate when $\tau_{\mathrm{na}}^{\mathrm{tot}}$ is short, as shown below for the unplugged fusion case. The values of $f$ arise differently in the three examples. For the laboratory case the effective non-adiabatic volume fraction is about 12\%, and with the moderate depletion $n_{\mathrm{na}}/n = 0.763$ this gives $f = 0.091$. For the two fusion cases the corresponding volume fraction is only about 1.6\%; with $n_{\mathrm{na}}/n$ close to unity this gives $f = 0.0160$ and $0.0163$, respectively.

In all three examples, \textit{nearly all escaping electrons are lost
through the adiabatic Pastukhov channel}. The global particle
confinement time is therefore well approximated by $\tau_{eP}$,
using the self-consistent ambipolar potential.

In the unplugged fusion case, Eq.~(5) gives the fraction of ions
in the non-adiabatic region as
\[
  f=\frac{\tau_{na}^{\rm tot}}{\tau_{na}^{\rm tot}+\tau_{\rm tr}}
   \approx \frac{0.433}{0.433+26.7}\approx 0.0160,
\]
using the times in ms from Table~1. This region thus contains only
$1.6\%$ of the ions, but its share of the total ion loss rate is
\[
  \frac{f/\tau_{na}^{\rm tot}}{1/\tau_{\rm cusp}}
  = f\,\frac{\tau_{\rm cusp}}{\tau_{na}^{\rm tot}}
  \approx 0.0160\,\frac{18.9}{0.433}\approx 70\%.
\]

Thus the non-adiabatic region contains only $1.6\%$ of the ions
but accounts for about $70\%$ of the ion losses. The electron
barrier adjusts until the electron loss rate matches the total
ion loss rate. For the plasma parameters considered here, a
measured value of $\Delta\phi$ would therefore allow
$\tau_{\rm cusp}$ to be estimated from the Pastukhov formula,
while predicting $\Delta\phi$ \textit{requires the ion loss and transport
model}.

\section{Discussion}

Can reduced turbulent transport from the bulk plasma into the
non-adiabatic region bring $\tau_{\rm cusp}$ into the fusion-relevant
range without ion plugging? The unplugged fusion case
in Table~1 indicates that the answer is no. Although the ambipolar potential adjusts
as the inward transport weakens, the ions encounter no positive
barrier, so Eq.~(8) gives $\tau_{\rm Coul}=61.4$~ms at the specified
density, ion temperature and mirror ratio. Equation~(7) then shows that as inward transport is suppressed,
$\tau_{\rm cusp}$ increases from $18.9$~ms towards this bulk-ion confinement time.

It is nevertheless of interest whether $\textbf{E}\times \textbf{B}$ shear can substantially reduce $D_{\mathrm{turb}}$ in a fusion-relevant cusp. The Lorentzian suppression becomes appreciable for $\omega_E/\gamma_0 \gtrsim 1$. Equations~(39) and (54) give
\begin{equation}
  \frac{\omega_E}{\gamma_0} \approx \frac{2\xi_\phi T_e}{B_P \ell_h^2}\,
  \frac{d_P}{c_s}\sqrt{\frac{c_R}{g_n}} ,
  \label{eq:shearratio}
\end{equation}
where $\ell_h = \min(L_n, a - d_P)$ and $T_e$ is expressed in eV. For the fusion parameters in Table~1, $R_c = 1.60\,\mathrm{m}$ and $\Delta r = 2.18\,\mathrm{m}$. In the strongly hollow reference limit, $g_n = 1$ and $\ell_h = L_n = d_P$, the ratio is about 0.16 for $\xi_\phi = 1$. For the self-consistent unplugged profile, $L_n = 13.3\,\mathrm{m}$ exceeds $\Delta r$, so that $\ell_h = \Delta r$, and the ratio drops to about 0.02. Shear then changes $\tau_{\mathrm{turb}}$ by less than 0.1\%, and $\tau_{\mathrm{cusp}} = 18.9\,\mathrm{ms}$ is unaffected.

The shear estimate is strongly sensitive to the width $\ell_h$ of the potential variation, since $\omega_E/\gamma_0 \propto \ell_h^{-2}$. A substantially thinner layer or a stronger radial potential could therefore produce much stronger decorrelation, but such a layer is not expected to be generated by the loss-cone-driven hollow profile alone. It would instead require either an externally imposed potential (for example driven flows) or a self-organized transport barrier of the kind formed at an L--H-like transition in tokamaks, neither of which arises naturally in this geometry. At laboratory scale the shear amounts to $\omega_E/\gamma_0 \approx 0.09$, thus negligible. In the plugged fusion case, $\gamma_0 \propto g_n^{1/2}$ is strongly reduced by the flattened profile, giving $\omega_E/\gamma_0 \approx 0.67$ and an increase of $\tau_{\rm turb}$ by about 45\%. Since $\tau_{tr}$ is here set mainly by the density balance, this does not affect $\tau_{\rm cusp}$.

Strong ion plugging is required in the fusion example. With $\Phi/T_e = 10$ it raises $\tau_{\mathrm{cusp}}$ from 18.9\,ms to 5.92\,s, a factor of about 310. Plugging raises $n_{\mathrm{na}}$, which flattens the hollow profile and weakens both the interchange drive and the inflow feeding the non-adiabatic region; this negative feedback is included self-consistently through $g_n$. The closure gives $n_{na}/n = 1 - 2.6\cdot10^{-5}$, and $\tau_{tr}$ rises to about 49~s. This value is essentially fixed by the density balance, $\tau_{tr} \approx (V_{\rm cusp}/V_{na} - 1)\,\tau_{na}^{\rm tot}$ for $g_n \ll 1$, and is therefore insensitive to the details of the turbulence model. Nevertheless, the particle fraction in the ion non-adiabatic region remains small, $f = 0.0163$, because the effective volume ratio is $V_{\mathrm{cusp}}/V_{\mathrm{na}} \approx 61$. With $\tau_{\mathrm{na}}^{\mathrm{tot}} = 0.810$\,s and $\tau_{\mathrm{tr}} = 48.8$\,s, the non-adiabatic loss channel is therefore only weakly weighted in the global particle balance. The magnetized bulk channels instead become limiting, with $\tau_{eP} = 5.92$\,s and $\tau_{\mathrm{Coul}} = 6.61$\,s. \textit{The plugged cusp thus attains essentially the particle confinement of a plugged simple mirror with the same mirror ratio and ion barrier}, given by Eq.~(9). 

The nearly flat density profile limits the inflow into the non-adiabatic region. In the plugged fusion case, this region accounts for about $12\%$ of the total ion loss ($f\tau_{\rm cusp}/\tau_{na}^{\rm tot}
\approx 0.0163\times 5.92/0.810$), even though its loss rate per ion is considerably higher than in the bulk, as indicated
by Eq.~(25). This conclusion rests on the density-gradient closure of Eq.~(48); a stronger inflow would make the non-adiabatic channel limiting and reduce $\tau_{\mathrm{cusp}}$ below the mirror value. If the profile becomes flat or inverted, $g_n = 0$ and the hollow-profile interchange drive vanishes. Other possible instability mechanisms in such a profile are outside the scope of the present treatment.

The applied potential $\Phi$ is here treated as externally prescribed, and the particle balance of the plugging cell is not included. If the electrons of the central and plugging cells form a common population, the Boltzmann relation requires a plug-to-central density ratio $\exp(\Phi_{\mathrm{eff}}/T_e) \approx 19$ in the plugged case of Table~1. Sustaining the plugged state at moderate density ratios would instead require thermal isolation of the two electron populations, for example by a thermal barrier~[25]. Such plugging methods, developed for tandem mirrors and likely applicable also to cusps, are not treated here, but must be addressed before reactor conditions can be assessed.

The present model gives the \textit{particle} confinement time. The \textit{energy} carried out of the cusp can be estimated from Maxwellian effusion, that is, Eqs.~(A5)-(A7); the escaping particles leave the non-adiabatic region with a mean kinetic energy equal to the barrier energy plus twice the species temperature. The factor two arises because the escape flux is weighted by $v_\parallel$, which favours fast particles: the parallel energy in excess of the barrier then averages $T_s$ rather than $T_s/2$, and the perpendicular motion contributes a further $T_s$. For the plugged case in Table~1, this gives about $9.0\,T_e$ per electron and $5.0\,T_i$ per ion. The difference reflects ambipolarity: electrons are scattered into the loss cone much faster than ions, so the electron barrier must be correspondingly higher for the two loss rates to balance. 

Since the electrostatic field is conservative, the net work it does on an escaping particle depends only on the potential difference $\Delta\phi$ between the cusp and the wall, not on the path across the plug. An ion gains $e\Delta\phi$: it loses $e\Phi_{\mathrm{eff}}$ climbing the plug but gains $e\Phi$ on the far side. An electron loses $e\Delta\phi$, climbing out of the plasma potential. For ambipolar losses these contributions cancel, so that the field merely transfers energy from electrons to ions, and the energy reaching the wall equals that leaving the plasma, about $14\,T_e$ per ion-electron pair in the plugged case (with $T_i=T_e$). A full reactor assessment would also require the energy confinement time and the power needed to sustain the plug.

\section{Conclusion}
The particle confinement time of a plasma cusp is estimated from the combined and simultaneous processes of effusion and diffusion. Plasma cusp confinement modelling is complex because it is governed by a plethora of phenomena, including nonlinear, turbulent processes. The magnetic geometry of the plasma loss channels governs the effusion time scale ($\tau_{na}$) due to non-adiabatic particle motion in the vicinity of the O-point. Plasma diffusional losses are modelled from classical ($\tau_{class})$ and turbulent $(\tau_{turb})$ diffusion. Diffusion in velocity space into the magnetic loss cone through particle collisions in the bulk plasma $(\tau_{Coul})$ is also included in the analysis. The effects of ambipolar electric fields and externally applied electric field potentials for ion plugging are given particular attention.

A complete set of formulas for the global cusp confinement time $\tau_{cusp}$, including the self-consistent ion--electron ambipolarity condition, is summarized in Appendix D.

Table~1 gives $\tau_{\rm cusp}$ for a laboratory plasma and for
a fusion plasma with and without ion plugging. In each case,
$\tau_{na}^{\rm tot}<\tau_{\rm Coul}$ and
$\tau_{\rm turb}\ll\tau_{\rm class}$.

In all three examples, $\tau_{\rm cusp}\approx\tau_{eP}$ at the
self-consistent potential: the adiabatic channel accounts for
nearly all electron losses, while the ion loss and transport
processes determine the electron barrier required by ambipolarity.
 In the laboratory case,
$\tau_{\rm cusp}\approx\tau_{\rm Coul}$. In the unplugged fusion
case, $\tau_{na}^{tot}\ll\tau_{\rm tr}$, so Eq.~(7) gives
$\tau_{\rm cusp}\approx
(\tau_{\rm tr}^{-1}+\tau_{\rm Coul}^{-1})^{-1}$.
Here turbulent diffusion dominates the inward transport, giving
$\tau_{\rm tr}\approx\tau_{\rm turb}/g_n$ by Eq.~(6).
Under strong ion plugging, the density-gradient feedback strongly suppresses the turbulent inflow, so that instead the adiabatic bulk-particle channels become limiting. In the plugged example $\tau_{eP}\approx5.92$~s and $\tau_{Coul}\approx6.61$~s, giving $\tau_{cusp}\approx5.92$~s, close to the confinement time of a plugged simple mirror device with the same mirror ratio and ion barrier.

Notably, for calculating $\tau_{turb}$, the density fluctuation level $|\tilde{n}|/\langle n \rangle$ need not be prescribed: it is here estimated self-consistently from finite-Larmor-radius marginal stability and mixing-length saturation.

At fixed $g_n$, $c_R$ and $\epsilon_P$, the unsheared diffusivity
scales as $D_q\propto T_i^{3/4}/B_{\mathrm{cusp}}^{1/2}$.
This is the same scaling as for Bohm diffusion evaluated at $B_P$. 

The shear correction depends on the radial extent of the potential
variation, which we estimate from the self-consistent density
profile. For the two unplugged examples it is negligible.

\section*{Acknowledgements}
Discussions with colleagues at the Novatron CompPhys team are gratefully acknowledged. The author acknowledges the use of Anthropic's Claude and OpenAI's ChatGPT for discussions of the physical arguments, checking derivations and dimensional consistency, and for assistance with language and presentation. Any AI-assisted scientific reasoning has been verified by the author, who takes full responsibility for the content.

\vspace{\baselineskip}

\noindent\textbf{Funding.} This work was funded by Novatron Fusion Group AB.

% References

\section*{Appendix A - geometry and derivation of $\tau_{na}$}
\setcounter{equation}{0}
\renewcommand{\theequation}{A\arabic{equation}}

In Figure 3, the full line-cusp width $\delta_L$ and the point-cusp
radius $\delta_p$ characterize a generic flux surface of the local
biconic cusp geometry. $R_r$ denotes the radial distance from the magnetic null to the line-cusp throat and $R_z$ the axial distance to either point-cusp throat. The geometrical relations derived below apply to any such flux surface. Thus, when the geometry of the ion
non-adiabatic region is considered, the substitutions
$\delta_L\rightarrow\delta_{L,na}$ and
$\delta_p\rightarrow\delta_{p,na}$ are made. For the electron
non-adiabatic region, the corresponding substitutions are
$\delta_L\rightarrow\delta_{L,e}$ and
$\delta_p\rightarrow\delta_{p,e}$.

The ions are non-adiabatic in the inner region defined by the ion
magnetic-moment criterion. The electrons are non-adiabatic only in a
considerably smaller central subregion; over the remainder of the ion
non-adiabatic region they remain magnetized and are loss-cone confined.
Direct ion effusion and direct electron effusion must therefore be
evaluated using their respective non-adiabatic geometries. The
non-adiabatic boundaries and their species dependence are derived in
Appendix B.

\begin{figure}[h!]
	\centering
	\includegraphics[width=4in]{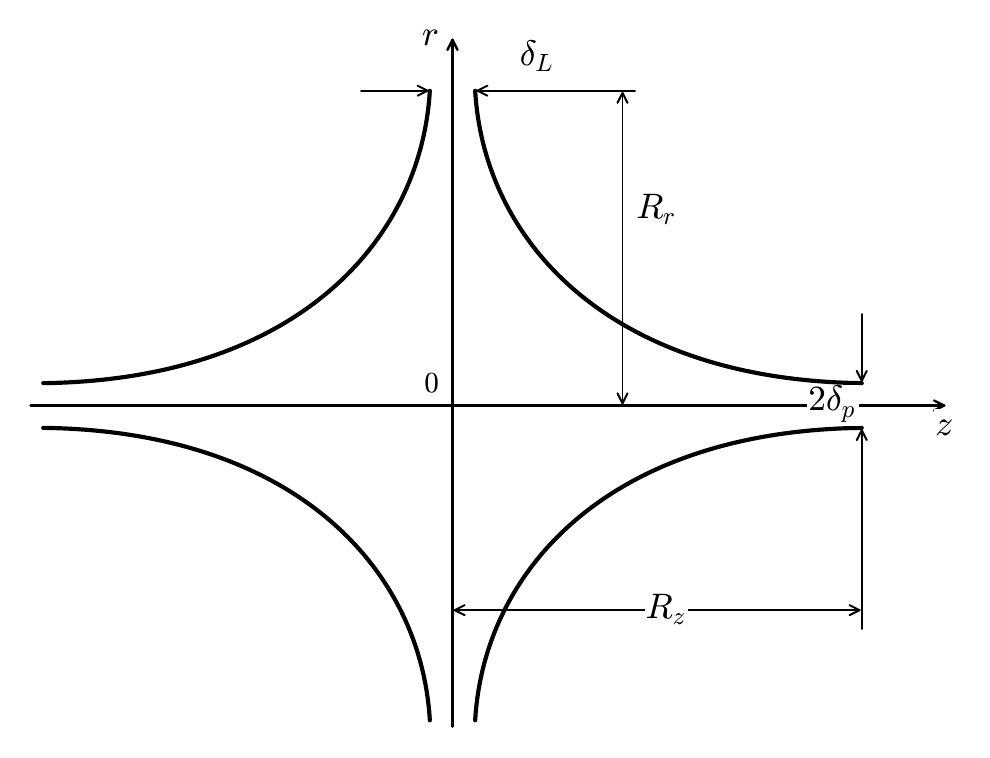}
	\caption{Biconic cusp geometry.}
\end{figure}

Global ambipolarity is not imposed separately on these direct effusion
fluxes. Instead, direct electron effusion is combined with the
Pastukhov--Cohen loss of the magnetized electrons, and the total electron
loss is equated to the total ion loss as described in Section 2.2.1.
An expression for the particle confinement time $\tau_{na}$ of the
inner ion non-adiabatic cusp region is now derived.

The total particle loss rate associated with non-adiabatic ion effusion, for $N_L$ line and $N_p$ point cusps, is
\begin{equation}
	F_{na}=2\left[
	\sum_{k=1}^{N_L}\Gamma_{Li}^k\,2\pi {R_r}\delta_{L,na}+
	\sum_{k=1}^{N_p}\Gamma_{pi}^k\,\pi\delta_{p,na}^2
	\right] \; .
\label{eq:A1}
\end{equation}
The analysis is restricted to quasineutral plasmas with singly charged ions. The factor of two corresponds to the total ion-plus-electron particle loss required by global ambipolarity.

We write $\Gamma_{\alpha s}^{k}=n_\alpha^k\langle v\rangle_{\alpha s}^{k}$, where $\alpha$ denotes line ($L$) or point ($p$) cusp and $s$ denotes electrons ($e$) or ions ($i$). The net flow velocity through a throat is written $\langle v\rangle_{\alpha s} = \gamma_\alpha v_{\alpha s}$, as in Section 2.2, where $v_{\alpha s}$ is the mean speed of the escaping population and $\gamma_\alpha$ is the magnetic transmission factor, that is the fraction of the local flux that passes the throat rather than being mirrored back. It is derived below, and is to be evaluated for the non-adiabatic geometry of the species whose direct effusion is being calculated. Thus the ion fluxes entering Eq. (A1) use the ion geometry, whereas direct electron effusion uses the smaller electron geometry derived in Appendix B.

\subsection*{Magnetic mirroring effects}

The factors $\gamma_L$ and $\gamma_p$ account for the magnetic reduction of the escaping flux. In the physical non-adiabatic cusp plasma regions, particles are assigned new pitch angles randomly and locally in the weak-field region. The corresponding escape probabilities, that is the mirror ratios, depend on the magnetic fields at the points where the pitch angles are randomized. A fully detailed treatment would therefore require an average over the randomization points on each flux surface. In the present reduced treatment, however, this local stochastic process is represented by effective,
throat-based mirror factors. Thus, $\gamma_L$ and $\gamma_p$ are interpreted as average magnetic transmission factors associated with the line-cusp and point-cusp throats, respectively.

We will now show that $\gamma_L=1/(4R_{ML})$ and $\gamma_p=1/(4R_{Mp})$ where $R_{ML}$ and $R_{Mp}$ are effective magnetic mirror ratios, corresponding to the line and point cusp throats. Expressions for the fluxes $\Gamma_{Ls}$ and $\Gamma_{ps}$, dependent on electric potential forces (electrostatic or ponderomotive), will subsequently be derived.

For a mirror ratio $R_M=B_{max}/B_{min}$, the loss cone half-angle $\theta_{LC}$ is given by
\begin{equation}
	\sin^2\theta_{LC} = \frac{1}{R_M} \ .
\end{equation}
The flow of particles of speed $v$ per unit area through a surface, and thus through a hemisphere in velocity space, is
\begin{equation}
	\Gamma = n\langle v \rangle = nv \int_\text{hemisphere} \cos \theta \frac {d\Omega}{4\pi} \;.
\end{equation}

Accounting for that only the particles inside the loss cone will flow out of the cusp, we obtain, using spherical coordinates
\begin{equation}
	\Gamma = nv \int_{0}^{\theta_{LC}} \int_{0}^{2\pi} \cos \theta \, \frac{\sin \theta d\theta d\phi}{4\pi}  = nv \frac{1}{4}\sin^2 \theta_{LC} = \frac{nv}{4R_M} \;.
\end{equation}
For the case of multiple cusp throats inside the hemisphere, with different associated densities, Eq. (A4) is straightforwardly generalized. We thus obtain $\gamma_L=1/(4R_{ML})$ and $\gamma_p=1/(4R_{Mp})$. Estimates of the mirror ratios $R_{ML}$ and $R_{Mp}$ are calculated in Appendix B. The result assumes, of course, that the particle motion is negligibly randomized during a single transit time.

\subsection*{Electric field effects}

We next turn to calculating the particle fluxes $\Gamma_{Ls}$ and $\Gamma_{ps}$, related to electric field effects. The particles in the cusp are assumed to be under the influence of two
electrostatic fields. The first is the \textit{internal} potential
$\Delta \phi = \phi_0-\phi_W > 0$, where $\phi_0$ is the characteristic
potential of the non-adiabatic cusp region and $\phi_W$ is the potential at
the wall, or expander, beyond the plugged cell. The second is the \textit{external}
potential $\Phi$ just outside the cusp throat. The potential difference
between the exterior tandem plasma and the cusp region is
$\Phi_{\text{eff}} = \Phi-\phi_0$. The escaping particles are those able to
reach the wall: ions must overcome $\Phi_{\text{eff}}$, electrons
$\Delta\phi$, the external potential being a well rather than a barrier for
the latter. We assume $\Phi \geq 0$ and $\Delta \phi>0$. 

Collisions are neglected during the escape orbit itself, so that the total energy $\tfrac{1}{2}mv^2+q\phi$ is conserved from the cusp region out to the
barrier. The distributions are taken to be Maxwellian at $\phi_0$, as
maintained by collisions on the longer time scale $\tau_{ss}$. The fluxes
derived below are therefore instantaneous fluxes of a Maxwellian population,
and constitute a steady loss rate in the sense that the escaping part of the
distribution is continuously replenished.

We write the particle flow through a cusp throat, for each species $s$, with velocity distribution $f_s(\textbf v)$, as

\begin{equation}
	\Gamma_s = 4\gamma_\alpha \int_{v_\parallel>0} v_\parallel f_s(\textbf v)d^3v \; ,
\end{equation}
where $\gamma_\alpha$ stands for either of $\gamma_L$ or $\gamma_p$. The prefactor $4\gamma_\alpha = \sin^2\theta_{LC} = 1/R_{M\alpha}$ is the
loss-cone fraction: note that the factor $1/4$ carried by $\gamma_\alpha$ is the
one-sided flux factor of Eq.~(A3), which is already contained in the
half-space integral above. For a Maxwellian and vanishing potentials the
integral equals $(n/4)\sqrt{8eT_s/\pi m_s}$, so that Eq.~(A5) yields
$\Gamma_s = (n/4R_{M\alpha})\sqrt{8eT_s/\pi m_s}$, that is Eq.~(A4) with $v$
replaced by the Maxwellian mean speed.

For example, if $\Delta \phi$ acts retarding on the particle (in this case an electron), a minimum parallel velocity is required for outward flow, that is contributions come only from particles for which
\begin{equation}
	\frac {1}{2} m_sv_\parallel^2 > \Delta U \; ,
\end{equation}
where
\begin{equation}
	\Delta U = e \Delta \phi \; .
\end{equation}

Now define $\Gamma_{\alpha s 0}$ as the particle flux through cusp throat $\alpha$ ($L$ or $p$) in the field-free case ($\Delta\phi = \Phi = 0$), where $n_\alpha = n_{na}$, the characteristic density of the non-adiabatic region:
\begin{equation}
    \Gamma_{\alpha s 0} = \gamma_\alpha\, n_{na} \sqrt{\frac{8e T_s}{\pi m_s}}.
\end{equation}

Since the plasma is assumed thermalized, the Boltzmann relation determines the electron population able to reach the wall, equivalent to the electron density at the top of the confining barrier:
\begin{equation}
	n_{\alpha} = n_{na}\, e^{-(\Delta\phi)_{\alpha}/T_e} \; .
\end{equation}

\textit{Electrons} are accelerated by $\Phi_{\alpha}$ outside the throat, so
the plugged region presents no barrier to them. However, those that cannot subsequently
climb the drop $(\Delta\phi)_{\alpha}$ to the wall are reflected at its outer
end and return, and are not lost. The escaping electron population is
therefore that satisfying $\tfrac{1}{2}m_e v_\parallel^2 > e(\Delta\phi)_{\alpha}$, weighted by the Boltzmann factor (A9), thus
\begin{equation}
    \Gamma_{\alpha e} = \gamma_\alpha\, n_{\alpha} \sqrt{\frac{8eT_e}{\pi m_e}} = \gamma_\alpha\, n_{na}\, e^{-(\Delta\phi)_{\alpha}/T_e} \sqrt{\frac{8eT_e}{\pi m_e}},
\end{equation}
which gives
\begin{equation}
    \;\Gamma_{\alpha e} = \Gamma_{\alpha e 0}\, \exp\!\left(-\frac{(\Delta\phi)_\alpha}{T_e}\right) \, .
\end{equation}

\textit{Ions} are accelerated outward from the cusp region, being at the potential $\phi_0$. Just outside the throat they encounter the barrier $e\Phi_{\alpha}$, thus only ions with $\tfrac{1}{2} m_i v_\parallel^2 \geq e\Phi_{{\alpha},\text{eff}} = e(\Phi_{\alpha}-\phi_0)$ at the cusp pass through.

With the distribution $f_i(\mathbf{v}') = n_{ic}\,(m_i/2\pi e T_i)^{3/2} \exp(-m_i v'^2 / 2 e T_i)$ in the central plasma, the ion flux becomes

\begin{equation}
	\Gamma_{\alpha i}=4\gamma_\alpha n_{na}\left(\frac{m_i}{2\pi eT_i}\right)^{3/2}
	\int_{v'_\parallel>v_{\min}} v'_\parallel\,e^{-m_iv'^2/(2eT_i)}\,d^3v' ,
\end{equation}
\begin{equation*}
v_{\min}=\left\{
	\begin{array}{ll}
	\sqrt{2e\Phi_{\alpha,\text{eff}}/m_i}\,, & \Phi_{\alpha,\text{eff}}>0\\[2pt]0\,, & \Phi_{\alpha,\text{eff}}\le 0
\end{array}\right.
\end{equation*}
The lower integration limit is non-zero only for a retarding barrier. If the potential is accelerating, that is $\Phi_{\alpha,\text{eff}}\le 0$, every outward-moving ion escapes and the integration extends over the full half-space.

Evaluating the integral in cylindrical velocity coordinates, the perpendicular part yields $2\pi (e T_i / m_i)$, while the parallel part, with the substitution $u = m_i v_\parallel'^2 / (2 e T_i)$, gives

\begin{equation}
	\int_{v_{\min}}^{\infty} v'_\parallel\, e^{-m_iv'^2_\parallel/(2eT_i)}\,dv'_\parallel
	=\frac{eT_i}{m_i}\, e^{-\max(\Phi_{\alpha,\text{eff}},\,0)/T_i} .
\end{equation}

Combining,

\begin{equation}
	\Gamma_{\alpha i}=\gamma_\alpha n_{na}\sqrt{\frac{8eT_i}{\pi m_i}}\; e^{-\max(\Phi_{\alpha,\text{eff}},\,0)/T_i} ,
\end{equation}	

or

\begin{equation}
\Gamma_{\alpha i}=\Gamma_{\alpha i0}
\exp\left(-\frac{\max(\Phi_{\alpha,\text{eff}},\,0)}{T_i}\right) .
\label{eq:A15}
\end{equation}

A potential that accelerates the ions cannot raise the escaping ion flux above the free one-sided value $\Gamma_{\alpha i0}$; the exponential factor in Eq.~(A15) therefore becomes unity for $\Phi_{\alpha,\rm eff}\leq0$. Equations (A11)--(A15) determine the direct effusive electron and ion fluxes from their respective non-adiabatic regions. Note that these fluxes are not required to be equal locally. The characteristic potential $\phi_0$ is instead determined by the \textit{global} ion-electron loss balance of Section 2.2.1, which also includes the Pastukhov loss of the magnetized electrons.

For a \textit{biconic cusp}, the point-cusp radius $\delta_p$ is related to the full line-cusp width $\delta_L$ by requiring that both throats are bounded by the same magnetic flux surface. We employ the local cusp field represented by $A_\theta=q_0rz$, $A_r=A_z=0$, so that $B_r=-q_0r$, $B_\theta=0$, $B_z=2q_0z$ and
\begin{equation}
	\psi(r,z)=q_0r^2z.
\end{equation}
Denoting the flux surface under consideration by $|\psi|=\psi_s$,
its edge at the line cusp is located at $r=R_r$ and
$|z|=\delta_L/2$, giving
\begin{equation}
	|\psi_s|=q_0R_r^2\frac{\delta_L}{2}.
\end{equation}

At the point-cusp throat, $|z|=R_z$ and $r=\delta_p$, so that
\begin{equation}
	|\psi_s|=q_0R_z\delta_p^2.
\end{equation}

Equating these expressions for the same boundary flux surface yields
\begin{equation}
	\delta_p^2 = \frac{R_r^2}{2R_z} \delta_L \; .
\end{equation}

The ion non-adiabatic line-cusp width $\delta_{L,na}$ and the
corresponding electron width $\delta_{L,e}$ are calculated from the
magnetic-moment breakdown criterion in Appendix B.

After specifying the external potential $\Phi$ at each cusp throat, Eqs. (A11)--(A15) determine the direct effusive fluxes for a specified $\phi_0$. The value of $\phi_0$ is obtained from the global ambipolarity condition of Section 2.2.1. With this information, the total ion-associated particle loss rate $F_{na}$ in Eq. (A1) can be calculated.

Having obtained $F_{na}$, the particle confinement time for the non-adiabatic cusp region with volume $V_{na}$ and average plasma density $n_{na}$, is given by

\begin{equation}
    \tau_{na}=\frac{2n_{na}V_{na}}{F_{na}} \; .
\label{eq:A2}
\end{equation}
With $N_{na}=2n_{na}V_{na}$, Eq. (A20) may equivalently be written
\begin{equation}
    \frac{N_{na}}{\tau_{na}}=F_{na} \; ,
\end{equation}
which is simply the definition of the direct non-adiabatic effusion time. The steady-state balance with transport from the bulk involves $\tau_{na}^{tot}$ when collisional replenishment is important, as described in Section 2.2.1.

The volume enclosed by a generic flux surface, whose full line-cusp throat width is $\delta$ is
\begin{equation}
	V(\delta)=
	\pi R_r^2\delta
	\left[
	\ln\left(\frac{2R_z}{\delta}\right)+1
	\right].
\end{equation}
This result is now derived for the flux surface $|\psi|=|\psi_s|$.
Since $|\psi_s|=q_0R_r^2\delta/2$, the radial boundary of the region
enclosed by this flux surface, for $|z|\geq\delta/2$, is given by
\begin{equation}
	r_b^2(z)
	=
	\frac{|\psi_s|}{q_0|z|}
	=
	\frac{R_r^2\delta}{2|z|}.
\end{equation}
For $|z|<\delta/2$, this expression would give $r_b>R_r$, so the
complete cross-section $0\leq r\leq R_r$ of the local cusp model is
enclosed by the flux surface. Its central, disc-shaped, contribution is
\begin{equation}
	V_1=\int_{-\delta/2}^{\delta/2}\pi R_r^2\,dz=\pi R_r^2\delta \; .
\label{eq:A7}
\end{equation}
For $\delta/2<|z|<R_z$, the cross-sectional area is $\pi r_b^2(z)$. The two symmetric outer parts consequently give
\begin{equation}
\begin{split}
	V_2&=2\int_{\delta/2}^{R_z}\pi r_b^2(z)\,dz\\
	&=\pi R_r^2\delta\ln\left(\frac{2R_z}{\delta}\right) \; .
\end{split}
\label{eq:A8}
\end{equation}
Thus $V(\delta)=V_1+V_2$ gives the expression above.

For the ion non-adiabatic region, setting
$\delta=\delta_{L,na}$ gives
\begin{equation}
	V_{na}
	=
	\pi R_r^2\delta_{L,na}
	\left[
	\ln\left(\frac{2R_z}{\delta_{L,na}}\right)+1
	\right].
\end{equation}
Similarly, for the electron non-adiabatic region,
\begin{equation}
	V_{na,e}
	=
	\pi R_r^2\delta_{L,e}
	\left[
	\ln\left(\frac{2R_z}{\delta_{L,e}}\right)+1
	\right].
\end{equation}

The volumes now computed refer to a single biconic cusp cell. The \textit{Novatron
central cell} standard configuration is a \textit{double cusp}, formed by two identical biconic cells
joined along the common symmetry axis at their inner point cusps. Each cell
retains its central magnetic null, its line-cusp ring and its outer point cusp,
while the two inner point cusps coalesce at the junction plane and are no longer loss channels. Thus in Eq.~(A1) we should set $N_L = 2$ line cusps and $N_p = 2$ point cusps.

For a Novatron double-cusp central cell the volumes of the two
biconic cells add directly. Hence
\begin{equation}
	V_{na}^{Nov}=2V_{na},
	\qquad
	V_{na,e}^{Nov}=2V_{na,e}.
\end{equation}

More generally, for a chain of $N_c$ identical cells,
\begin{equation}
	V_{na}^{(N_c)}=N_cV_{na}.
\end{equation}

The corresponding non-adiabatic confinement time follows from Eq.~(A20); $\tau_{na}=2n_{na}V_{na}/F_{na}$. Writing the total particle loss rate of Eq.~(A1) as a sum over single-throat contributions, with $F_L=2\Gamma_{Li}\,2\pi {R_r}\delta_{L,na}$ and $F_p=2\Gamma_{pi}\,\pi\delta_{p,na}^2$ denoting the ion-associated total particle loss through one line and one point cusp, respectively, the single biconic cell and the Novatron cell feature
\begin{equation}
	F_{na} = F_L + 2F_p , \qquad F_{na}^{\mathrm{Nov}} = 2F_L + 2F_p .
\end{equation}

The ion non-adiabatic volume doubles,
$V_{na}^{\rm Nov}=2V_{na}$, whereas the loss rate does not since
the line cusps double ($N_L:1\rightarrow2$), while the number of
open point cusps remains two. Consequently,

\begin{equation}
	\frac{\tau_{na}^{\rm Nov}}{\tau_{na}}
	=
	\frac{2(F_L+2F_p)}
     	{2F_L+2F_p}
	=
	\frac{F_L+2F_p}{F_L+F_p}
	\in[1,2].
\end{equation}
approaching 1 in the line-cusp-dominated limit ($F_L \gg F_p$) and $2$ in the
point-cusp-dominated limit ($F_p \gg F_L$). With the geometric relation
$\delta_{p,na}^2 = R_r^2\delta_{L,na}/(2R_z)$, for $R_r\approx R_z$ the line-cusp throat presents the larger area, so for
comparable throat flux densities the ratio falls in the lower part of this range and
$\tau_{na}$ is only modestly improved by the doubled volume.

Each cell keeps the same $\delta_{L,na}$ and outer
$\delta_{p,na}$ as a single biconic cusp; only the inner throat
differs, where the field is mirror-like rather than an open loss channel.

 \section*{Appendix B - non-adiabatic region geometry}
 \setcounter{equation}{0}
 \renewcommand{\theequation}{B\arabic{equation}}

The boundaries of the inner non-adiabatic regions of the cusp, for both
ions and electrons, can be calculated from the magnetic flux function
$\psi(r,\theta,z)=q_0r^2z$, with $q_0$ constant. The boundary in the
$(r,0,z)$-plane between the ion non-adiabatic region and the adiabatic
magnetized bulk plasma is represented by the two symmetric surfaces
$|\psi|=\psi_P$. Its full line-cusp width and point-cusp radius are
denoted by $\delta_{L,na}$ and $\delta_{p,na}$, respectively.

Within $|\psi|\leq\psi_P$ the ion orbits violate the adiabaticity
criterion that the magnetic field should be of limited variation over a Larmor radius, whereas ions
outside this region are approximately adiabatic. The corresponding
electron non-adiabatic region is considerably smaller; its line-cusp
width and point-cusp radius are denoted by $\delta_{L,e}$ and
$\delta_{p,e}$.

We will now determine a relation for $q_0$ in order to calculate $\psi_P$. In Appendix A the magnetic field was given as $\textbf{B}=(-q_0r,0,2q_0z)$. Thus
\begin{equation}
	B = q_0\sqrt{r^2+4z^2} 
	\label{eq:B1}
\end{equation}
\begin{equation}
	\nabla B = q_0(\frac{r}{\sqrt{r^2+4z^2}},0,\frac{4z}{\sqrt{r^2+4z^2}}) =\frac{q_0^2}{B}(r,0,4z) 
	\label{eq:B2}
\end{equation}
\begin{equation}
	|\nabla B| = \frac{q_0^2}{B}\sqrt{r^2+16z^2} \; .
	\label{eq:B3}
\end{equation}
Hence the magnetic field scale length
\begin{equation}
	L_B(r,0,z) = \frac{B}{|\nabla B|} = \frac{B^2}{q_0^2} \frac{1}{\sqrt{r^2+16z^2}} \; .
	\label{eq:B4}
\end{equation}

Using the approximation
\begin{equation}
	B_{cusp} \approx B(R_r,0,0) = q_0R_r \; ,
	\label{eq:B5}
\end{equation}

there obtains
\begin{equation}
	q_0 \approx \frac {B_{cusp}}{R_r} \; .
	\label{eq:B6}
\end{equation}

In order to find the point $P$, we need to minimize the distance between points on a flux line and the origin O. We thus minimize, with respect to $r$,
\begin{equation}
	d^2 = (r-0)^2+(z-0)^2 = r^2 + \frac{\psi^2}{q_0^2r^4} 
	\label{eq:B7}
\end{equation}
to obtain
\begin{equation}
	\textbf{r}_P = \big (\frac{\psi_P}{q_0}\big)^{1/3}(2^{1/6},0,2^{-1/3}) = \big (\frac{R_r\psi_P}{B_{cusp}}\big)^{1/3}(2^{1/6},0,2^{-1/3})\; .
	\label{eq:B8}
\end{equation}

The ion Larmor radius at $\textbf{r}_P=(r_P,0,z_P)$ can now be computed;
\begin{equation}
	r_{Li,P} = \frac{m_iv_{i\perp}}{eB_P} = \frac{m_iv_{i\perp}}{eB_{cusp}} \frac{R_r}{\sqrt{r_P^2+4z_P^2}} \; .
	\label{eq:B9}
\end{equation}
Next we define the adiabaticity parameter $\epsilon_P$;
\begin{equation}
	\frac{r_{Li,P}}{L_B} \equiv \epsilon_P \; .
	\label{eq:B10}
\end{equation}
For a suitably chosen value of $\epsilon_P$, the region $|\psi|\leq\psi_P$ is characterized by non-adiabatic ion motion, whereas ions outside this region are approximately adiabatic. Combining Eqs. (B4) and (B8)-(B10), using $v_\perp^2=(2/3)v_{Ti}^2$, there obtains, at $\textbf r = \textbf r_P$,
\begin{equation}
	L_B = r_P \; ,
	\label{eq:B101}
\end{equation}
since
\begin{equation}
	\psi_P=\frac{2}{3\sqrt{3}} \sqrt{\frac{R_r}{B_{cusp}}} \big(\frac{m_iT_i}{e}\big)^{3/4} \frac{1}{\epsilon_P^{3/2}} \; .
	\label{eq:B11}
\end{equation}

The ion non-adiabatic boundary intersects $r=R_r$ at $z=\delta_{L,na}/2$. Hence, using $\psi=B_{cusp}r^2z/R_r$,  $\psi_P=R_rB_{cusp}\delta_{L,na}/2$, and
\begin{equation}
	\delta_{L,na} = \frac{2\psi_P}{R_rB_{cusp}}\; .
	\label{eq:B12}
\end{equation}

The distance from the point $P$, on the flux surface $\psi = \psi_P$, to the origin is
\begin{equation}
	d_P = \sqrt{r_P^2+z_P^2} = \sqrt{\frac{3}{2}} \; r_P \; .
	\label{eq:B13}
\end{equation} 

Since $\psi_P\propto(mT)^{3/4}$ from Eq.~(B12), the corresponding quantities for electrons follow by replacing $m_iT_i$ by $m_eT_e$. More generally, for species $s$,
\begin{equation}
	\delta_{L,s}=\frac{2\psi_{P,s}}{R_rB_{cusp}} \; .
\end{equation}
One therefore obtains, for same $\epsilon_P$ for electrons as for ions,
\[
	\frac{\delta_{L,e}}{\delta_{L,na}}=\left(\frac{m_eT_e}{m_iT_i}\right)^{3/4},\qquad
	\frac{\delta_{p,e}}{\delta_{p,na}}=\left(\frac{m_eT_e}{m_iT_i}\right)^{3/8},\qquad
	\frac{d_{P,e}}{d_P}=\left(\frac{m_eT_e}{m_iT_i}\right)^{1/4},
\]
using Eq. (A19).

For $T_e=T_i$ these relations reduce to
$\delta_{L,e}/\delta_{L,na}=(m_e/m_i)^{3/4}=2.1\cdot10^{-3}$,
$\delta_{p,e}/\delta_{p,na}=(m_e/m_i)^{3/8}=4.6\cdot10^{-2}$
and $d_{P,e}/d_P=(m_e/m_i)^{1/4}=0.13$ for a deuterium plasma.
Both non-adiabatic cusp-throat areas scale with their corresponding
line-cusp widths, so the electron non-adiabatic region is a small
subvolume of the ion one; it features only about 0.2\% of its throat
area. It does not follow from this that the electron escape should be
neglected, as seen at the end of this appendix.

The corresponding volume fraction of the genuinely non-adiabatic electron region is
\begin{equation}
	\epsilon_e=\frac{V_{na,e}}{V_{na}}=
	\frac{\delta_{L,e}}{\delta_{L,na}}
	\frac{\ln(2R_z/\delta_{L,e})+1}{\ln(2R_z/\delta_{L,na})+1}.
\end{equation}
For the laboratory and fusion parameters of Table 1, using the
corresponding non-adiabatic full line-cusp widths, this gives
$\epsilon_e\approx3.9\cdot10^{-3}$ and
$3.4\cdot10^{-3}$, respectively.

It may be of interest to calculate the ion Larmor radius $r_{Li,P}$ at the point $P$. Employing Eqs. (B10), (B11) and (B14) there results
\begin{equation}
	\frac{r_{Li,P}}{d_P} = \sqrt \frac{2}{3} \; \epsilon_P \; .
	\label{eq:B14}
\end{equation} 

Next, we calculate a typical mirror ratio $R_M$ for ions in the non-adiabatic region by first evaluating the minimum magnetic-field strength along field lines with a specified distance to the boundary of the non-adiabatic domain. In the local cusp approximation, along a given field line $\psi=\mathrm{const}$, one may eliminate $r$ through $r^2=\psi/(q_0z)$, yielding
\begin{equation}
	B(z;\psi)=q_0\sqrt{\frac{\psi}{q_0z}+4z^2}.
\end{equation}
By minimizing $B(z;\psi)$ along a field line, there obtains
\begin{equation}
	B_{\min}(\psi)=\sqrt{3}\,q_0^{2/3}\psi^{1/3},
\end{equation}
at the point
\begin{equation}
	(r,z)=\left(\sqrt{2},\frac{1}{2}\right)\left(\frac{\psi}{q_0}\right)^{1/3}.
\end{equation}

We now consider the $z>0$ branch and write $\psi=\kappa\psi_P$, where $0<\kappa\leq1$ and $\kappa=1$ denotes the boundary of the ion non-adiabatic region. Using $q_0=B_{\rm cusp}/R_r$ and $\psi_P=R_rB_{\rm cusp}\delta_{L,na}/2$, one finds
\begin{equation}
	B_{\min}(\kappa\psi_P)=\sqrt{3}\,B_{\rm cusp}\left(\frac{\kappa\delta_{L,na}}{2R_r}\right)^{1/3}.
\end{equation}
At the line-cusp throat, $B_{\mathrm{throat},L}\approx B_{\rm cusp}$, and hence
\begin{equation}
	R_{ML}(\kappa)=\frac{B_{\mathrm{throat},L}}{B_{\min}(\kappa\psi_P)}
	=\frac{1}{\sqrt{3}}\left(\frac{2R_r}{\kappa\delta_{L,na}}\right)^{1/3}.
\end{equation}
At the point-cusp throat, $r \le \delta_{p,na} \ll R_z$ and $z \approx R_z$.
Eq.~(B1) with $q_0 = B_{\rm cusp}/R_r$ gives
$B_{{\rm throat},p} \approx 2q_0R_z = 2(R_z/R_r)B_{\rm cusp}$. Since each
field line connects the two throats and thus shares $B_{\min}$, it follows that
\begin{equation}
	R_{Mp}(\kappa)\approx 2\frac{R_z}{R_r}R_{ML}(\kappa).
\end{equation}

The local transmission factor (see Appendix A) for throat $\alpha=L,p$ is
\begin{equation}
	\gamma_\alpha(\psi,\ell)=\frac{B(\psi,\ell)}{4B_{\mathrm{throat},\alpha}(\psi)}.
\end{equation}
Averaging over the randomization points on a given flux surface gives
\begin{equation}
	\langle\gamma_\alpha\rangle(\psi)=
	\frac{\langle B\rangle_{\mathrm{rand}}(\psi)}{4B_{\mathrm{throat},\alpha}(\psi)}.
\end{equation}
Here
\begin{equation}
	\langle B\rangle_{\mathrm{rand}}(\psi)=\int B(\psi,\ell)w_\psi(\ell)\,d\ell \; ,
\end{equation}
where $w_\psi(\ell)$ is a normalized weighting function.
To obtain an explicit reduced form, we simply adopt the ansatz
\begin{equation}
	\langle B\rangle_{\mathrm{rand}}(\psi)=\chi B_{\min}(\psi),\qquad \chi\geq1.
\end{equation}
Thus \textit{the line-cusp transmission factor} on a flux surface is, using Eq. (B22),
\begin{equation}
	\langle\gamma_L\rangle(\kappa)=\frac{\chi}{4R_{ML}(\kappa)}
	=\frac{\chi\sqrt{3}}{4}\left(\frac{\kappa\delta_{L,na}}{2R_r}\right)^{1/3},
\end{equation}
whereas, using Eq. (B23), \textit{the point-cusp transmission factor} becomes
\begin{equation}
	{\langle\gamma_p\rangle(\kappa)\approx \frac{R_r}{2R_z}\langle\gamma_L\rangle(\kappa).}
\end{equation}
A second averaging step over the non-adiabatic flux surfaces defines
\begin{equation}
	\gamma_{L,\mathrm{eff}}=\int_0^1\langle\gamma_L\rangle(\kappa)W(\kappa)\,d\kappa,
	\qquad \int_0^1W(\kappa)\,d\kappa=1.
\end{equation}
In the simplest approximation, we may set
\begin{equation}
	W(\kappa)=1.
\end{equation}
The line-cusp averaged \textit{ion} transmission factor then becomes
\begin{equation}
	\gamma_{L,\mathrm{eff}}=\frac{\chi\sqrt{3}}{4}\left(\frac{\delta_{L,na}}{2R_r}\right)^{1/3}
	\int_0^1\kappa^{1/3}\,d\kappa.
\end{equation}
Thus
\begin{equation}
\gamma_{L,\mathrm{eff}}=\frac{3\sqrt{3}\chi}{16}\left(\frac{\delta_{L,na}}{2R_r}\right)^{1/3},
\qquad
\gamma_{p,\mathrm{eff}}\approx \frac{R_r}{2R_z}\gamma_{L,\mathrm{eff}}.
\end{equation}

For direct \textit{electron} effusion from the electron non-adiabatic region,
Eq.~(B33) applies with
$\delta_{L,na}\rightarrow\delta_{L,e}$.

Thus the line and point cusp throat transmission factors have the same mass and temperature scalings, but the point-cusp transmission factor is $R_r/(2R_z)$ times the line-cusp value in the present local magnetic-field model. 
Here \(\chi=1\) corresponds to maximal mirror ratio for each flux surface, while \(\chi>1\) increases the effective escape probability. 

A reasonable range is $\chi \approx 1-2$. Pitch-angle randomization occurs
only on the part of each field line where the ion motion is locally
non-adiabatic, $r_{Li}/L_B \gtrsim \epsilon_P$. Let us refer to this part as the
non-adiabatic segment of the field line. It lies around the field minimum of
the flux surface, whereas towards the throats the field is strong and the
motion adiabatic. Transmission is therefore determined by the pitch angle at
the point where the ion leaves the segment: beyond this point $\mu$ is
conserved, and the ion is either reflected or transmitted as in an ordinary
mirror. On all but the innermost flux surfaces, which carry most of the
throat area for $W(\kappa) = 1$, the segment is short and lies close to the
minimum, so that $\langle B\rangle_{\rm rand} \approx B_{\min}$. For
$\kappa = 0.5$, for example, the field at the segment ends is
$(1.1$--$1.5)B_{\min}$. On the innermost flux surfaces, and for ions in the
tail of the distribution, the segment extends further and
$\langle B\rangle_{\rm rand}/B_{\min}$ is larger. We therefore expect $\chi$ to lie moderately above unity, and use the conservative value $\chi = 2$ in the numerical examples. A more precise value
would require orbit calculations in the cusp field, which are beyond the
present reduced treatment. 

We now return to discuss the electron non-adiabatic region. Its smaller
cusp-hole dimensions do not lead to a proportionally long effusion time,
because the much larger electron thermal velocity partly compensates for
the reduced geometrical transmission. It is important, however, to
distinguish the confinement time of this small region from its direct
particle loss rate.

For species $s$, the line-cusp loss area is $A_{L,s}=2\pi {R_r}\delta_{L,s}$, whereas the point-cusp area is $A_{p,s}=\pi\delta_{p,s}^2$.

Since the geometrical relation
$\delta_{p,s}^2=R_r^2\delta_{L,s}/(2R_z)$ applies to each non-adiabatic
boundary, both cusp-throat areas have the same mass scaling
\begin{equation}
	A_s\propto\delta_{L,s}\propto m_s^{3/4}.
\end{equation}
Furthermore, from Eq. (B33),
\begin{equation}
	\gamma_{\alpha,\rm eff,s} \propto \left( \frac{\delta_{L,s}}{2R_r} \right)^{1/3}
\propto
	m_s^{1/4}, 
	\qquad \alpha=L,p.
\end{equation}

\noindent while the thermal velocity scales as $v_{T,s}\propto m_s^{-1/2}$. Consequently, for equal temperatures and comparable densities, the unretarded
direct effusive loss rate $F^{(0)}_s$ from the non-adiabatic region of
species $s$ scales approximately as
\begin{equation}
F^{(0)}_s \propto A_s\,\gamma_{\alpha,{\rm eff},s}\,v_{T,s}
\propto m_s^{1/2}, \qquad \alpha = L, p .
\end{equation}
Thus, for a deuterium plasma,
\begin{equation}
\frac{F^{(0)}_e}{F^{(0)}_i} \approx \left(\frac{m_e}{m_i}\right)^{1/2}
\approx 1.6\times10^{-2} .
\end{equation}

Direct \textit{effusion} from the electron non-adiabatic region is therefore \textit{much
smaller} than the corresponding ion effusion.

The effusion time of the electron non-adiabatic region behaves differently.
From Eq.~(A20), the unretarded direct effusion time of species $s$
scales as
$\tau^{(0)}_s \propto (V_{na,s}/A_s)/(\gamma_{\alpha,{\rm eff},s}v_{T,s})$,
where $V_{na,s}/A_s \propto R_r[\ln(2R_z/\delta_{L,s}) + 1]$ by
Eqs.~(A26) and (A27). With Eq.~(B35) and $v_{T,s} \propto m_s^{-1/2}$, for
equal temperatures, and a deuterium plasma,
\begin{equation}
\frac{\tau^{(0)}_{na,e}}{\tau^{(0)}_{na}} \approx
\frac{\ln(2R_z/\delta_{L,e}) + 1}{\ln(2R_z/\delta_{L,na}) + 1}
\left(\frac{m_e}{m_i}\right)^{1/4} \approx 0.2 .
\end{equation}
For the symmetric fusion parameters of Table~1 the logarithmic factor
increases from approximately 10.2 for ions to 16.4 for electrons. Together
with the reduced transmission factor this lengthens the electron effusion
time by a factor of approximately 12, whereas the larger electron thermal
velocity shortens it by the factor $(m_i/m_e)^{1/2} = 60.6$.

The small electron non-adiabatic region is therefore depleted relatively rapidly, but its short effusion time does not imply a direct electron loss comparable to the ion loss. Only the fraction $\epsilon_e$ of the ion non-adiabatic volume belongs to this electron subregion. The remaining electrons, including those occupying most of the ion non-adiabatic region, remain magnetized and are described by the electron Pastukhov-Cohen confinement time of Eq. (18). The quantities $\epsilon_e$ and $\tau^{tot}_{na,e}$ enter into the global ambipolarity condition of Section 2.2.1.

\section*{Appendix C - classical particle diffusion}
\setcounter{equation}{0}
\renewcommand{\theequation}{C\arabic{equation}} We will here derive an expression for the plasma confinement time associated with classical diffusion in cylinder geometry in the presence of a density gradient. In a magnetized plasma, the classical confinement time for particle diffusion perpendicular to a magnetic field, in cylinder geometry, is [2,3] 
\begin{equation}
	\tau_\perp = \frac{(\Delta r)^2}{5.8D_\perp} \; .
\end{equation}
where here $\Delta r=a-d_P=\rho R_r-d_P$, with $a$ and $d_P$ denoting the outer and inner radial boundaries of the bulk plasma. There is, of course, no sharp boundary flux surface separating the bulk plasma and the non-adiabatic region, which in turn makes the distance $\Delta r$ somewhat ad hoc.  However, since the choice of $\epsilon_P$ in Eq. (B10) also is ad hoc, there is little motivation to perform some sort of integration radially in order to attain more accurate results for $\tau_\perp$. Electron-ion collisions, in combination with a density gradient, dominate particle radial diffusion (ion-ion collisions cause only weak diffusion because of momentum conservation). The ambipolar diffusion coefficient is, accounting for radial variations, [5]:
\begin{equation}
	D_\perp(r) = \frac {r_{Le}^2} {\tau_{ei}} \big (1+\frac {T_i}{T_e} \big ) \; .
\end{equation} 
We have introduced the local electron radius $r_{Le}=m_ev_{\perp e}/(eB(r))$ and the electron-ion collision time
\begin{equation}
	\tau_{ei} = 3.3 \cdot 10^{11} \frac {T_e^{3/2}}{n \ln \Lambda} \; .
\end{equation} 
The perpendicular flow rate is
\begin{equation}
	\Gamma_\perp = -D_\perp \frac {dn}{dr} = \text{constant} \; 
\end{equation} 
in steady state in the slab approximation. We write
\begin{equation}
	\frac{dn}{dr} = - \frac {\Gamma_\perp}{D_\perp(r)} \; ,
\end{equation} 
and integrate radially to obtain
\begin{equation}
	\Delta n = n(a)-n(d_p) = - \Gamma_\perp \int_{d_P}^a \frac{dr}{D_\perp(r)} \; .
\end{equation} 
We define an effective diffusion coefficient $<D_{\perp}>$ through
\begin{equation}
	\langle \Gamma_\perp \rangle = - \langle D_\perp \rangle \frac {dn}{dr} \; .
\end{equation} 
Comparison with Eq. (C6) gives
\begin{equation}
	\langle D_\perp \rangle = \Delta r \big  ( \int_{d_P}^a \frac{dr}{D_\perp(r)} \big)^{-1} \; . 
\end{equation}
In the present linear magnetic field model we may approximate
\begin{equation}
	B(r) = B_a \frac {r}{a}
\end{equation}
and
\begin{equation}
	r_{Le} = r_{Lea} \frac{a}{r} \; ,
\end{equation}
where $B_a\approx(a/R_r)B_{cusp}=\rho B_{cusp}$ and $r_{Lea}$ denote the magnetic field and electron Larmor radius at the outer plasma boundary, respectively.
We now readily obtain 
\begin{equation}
	\int_{d_P}^a \frac{dr}{D_\perp(r)} = \frac{a\tau_{ei}}{3r_{Lea}^2} \big (1+\frac {T_i}{T_e} \big )^{-1} (1-\delta^3) \; ,
\end{equation}
with $\delta\equiv d_P/a=d_P/(\rho R_r)$.
After insertion into Eq. (C8), we find
\begin{equation}
	\langle D_\perp \rangle = \frac {3r_{Lea}^2}{\tau_{ei}} \frac {\big (1+\frac {T_i}{T_e} \big ) } {1+\delta+\delta^2} \; . 
\end{equation}

Combining Eqs. (C1) and (C12) we finally obtain, to first order in $\delta$,
\begin{equation}
	\tau_{class} = \langle \tau_\perp \rangle = \frac{(\Delta r)^2}{5.8 \langle D_\perp \rangle} \approx \frac{1-\delta}{17}\frac{a^2}{r_{Lea}^2} (1+\frac{T_i}{T_e})^{-1} \tau_{ei}  \; .
\end{equation}

\section*{Appendix D - Summary of $\tau_{cusp}$ equations}
\setcounter{equation}{0}
\renewcommand{\theequation}{D\arabic{equation}}

For convenience, the equations required for obtaining the cusp (or mirror/cusp) particle confinement time $\tau_{cusp}$ are compiled below. The cusp geometry is given by Figure 3.
Here $R_r$ is the radial distance from the magnetic null to the line-cusp throat, $R_z$ is the axial distance to either point-cusp throat, and $B_{cusp}$ denotes the line-cusp throat field.

The cusp confinement time is given by
\begin{equation}
	\tau_{cusp}=\frac{\tau_{na}^{tot}+\tau_{tr}}{1+\tau_{tr}/\tau_{Coul}} \; .
\end{equation}

The bulk-to-inner-region transport time $\tau_{tr}$ is given by
\begin{equation}
  \frac{1}{\tau_{\rm tr}}
  \approx g_n\left(
    \frac{1}{\tau_{\rm class}}+\frac{1}{\tau_{\rm turb}}
  \right).
\end{equation}
Here $g_n$, defined in Eq.~(D39), accounts for the fractional
density difference driving the inward flux, as discussed in
Section~2.4.1.

The fraction of the confined plasma inventory residing in the ion non-adiabatic region is computed from
\begin{equation}
	f=\frac{\tau_{na}^{tot}}{\tau_{na}^{tot}+\tau_{tr}} \; .
\end{equation}

Equivalently, in terms of the loss rates of the two regions;
\begin{equation}
	\frac{1}{\tau_{cusp}}=\frac{1-f}{\tau_{Coul}}+\frac{f}{\tau_{na}^{tot}} \; .
\end{equation}

\medskip
\textit{Collision times.}
\begin{equation}
	\tau_{ii}=2.09\cdot10^{13}\frac{T_i^{3/2}}{n\ln\Lambda}\sqrt{\frac{m_i}{m_p}}\quad\mathrm{s},
	\qquad
	\tau_{ei}=\tau_{ee}=3.3\cdot10^{11}\frac{T_e^{3/2}}{n\ln\Lambda}\quad\mathrm{s},
\end{equation}
with $\ln\Lambda = 32.2+\ln(T_e/\sqrt{n})$, temperatures in eV and density $n$ in m$^{-3}$.

\medskip
\textit{Magnetized bulk-ion confinement.}

The bulk-plasma ion confinement time is
\begin{equation}
	\tau_{Coul}=\max\Bigg[
	0.87\ln(R_M)\tau_{ii},\;
	\tau_{ii}\frac{\sqrt{\pi}}{2}\frac{R_M+1}{R_M}\ln(2R_M+2)
	\left(\frac{\Phi_{\rm eff}}{T_i}\right)
	\exp\left(\frac{\Phi_{\rm eff}}{T_i}\right)
	\Bigg] .
\end{equation}
Here $R_M=B_{cusp}/B_0$ denotes the bulk-plasma mirror ratio at the line cusp throat, with magnetic field $B_{cusp}$. At the central cell midplane the characteristic field is $B_0$. 
For a common applied potential $\Phi$ (possibly including a ponderomotive potential $\Psi/q$) at all throats, the effective ion barrier is
\begin{equation}
	\Phi_{\rm eff}=\Phi-\phi_0 \; .
\end{equation}
Here $\phi_0$ is the characteristic cusp potential. For unequal applied potentials $\Phi$, the lowest throat barrier is used in Eq.~(D6), as specified in Eq.~(D22).

\medskip
\textit{Non-adiabatic ion confinement.}

The total particle loss rate associated with direct non-adiabatic ion effusion is
\begin{equation}
	F_{na}=2\left[
	\sum_{k=1}^{N_L}\Gamma_{Li}^k\,2\pi {R_r}\delta_{L,na}+
	\sum_{k=1}^{N_p}\Gamma_{pi}^k\,\pi\delta_{p,na}^2
	\right] .
\end{equation}
Here $N_L=1$, $N_p=2$ for a biconic cusp and $N_L=2$, $N_p=2$ for a Novatron
central cell.
The corresponding confinement time is
\begin{equation}
	\tau_{na}=\frac{2n_{na}V_{na}}{F_{na}} \; ,
\end{equation}
with $n_{na}$ and $V_{na}$ denoting the characteristic density and volume of the non-adiabatic region.

The direct ion flux is
\begin{equation}
	\Gamma_{\alpha i}^{k}=\Gamma_{\alpha i0}^{k}
	\exp\left[-\frac{\max(\Phi_{\alpha,\rm eff}^{k},0)}{T_i}\right] ,
\end{equation}
with
\begin{equation}
	\Phi_{\alpha,\rm eff}^{k}=\Phi_\alpha^k-\phi_0,
\end{equation}
and
\begin{equation}
	\Gamma_{\alpha i0}^{k}=\gamma_{\alpha i}n_{na}\sqrt{\frac{8eT_i}{\pi m_i}} .
\end{equation}
The ion magnetic transmission factors are
\begin{equation}
	\gamma_{Li} = \frac{3\sqrt{3}\chi}{16}\left(\frac{\delta_{L,na}}{2R_r}\right)^{1/3},
	\qquad
	\gamma_{pi} = \frac{R_r}{2R_z}\gamma_{Li},
\end{equation}
with typically $\chi = 2$.

For a biconic cusp,
\begin{equation}
	V_{na}^{bic}=\pi R_r^2\delta_{L,na}\left[\ln\left(\frac{2R_z}{\delta_{L,na}}\right)+1\right],
\end{equation}
whereas for a Novatron central cell
\begin{equation}
	V_{na}^{Nov}=2V_{na}^{bic} .
\end{equation}

For the density-gradient closure, the effective total-to-non-adiabatic
volume ratio is approximated, using the cylindrical transport geometry
of Section 2.4.1, by
\begin{equation}
\frac{V_{\rm cusp}}{V_{na}}
\approx
\left(\frac{a}{d_P}\right)^2
=\left(\frac{\rho R_r}{d_P}\right)^2.
\end{equation}
This estimate is used only for converting regional particle inventories
to characteristic densities.

The full line-cusp width of the ion non-adiabatic region is
\begin{equation}
	\delta_{L,na}=\frac{2\psi_P}{R_rB_{cusp}},
\end{equation}

where
\begin{equation}
	\psi_P=\frac{2}{3\sqrt{3}}\sqrt{\frac{R_r}{B_{cusp}}}
	\left(\frac{m_iT_i}{e}\right)^{3/4}\frac{1}{\epsilon_P^{3/2}} .
\end{equation}
Here $\epsilon_P =r_{Li}/L_B$; the ion non-adiabaticity parameter. The corresponding point-cusp radius is
\begin{equation}
	\delta_{p,na}=\sqrt{\frac{R_r^2\delta_{L,na}}{2R_z}} .
\end{equation}

The boundary point $P$ is located at
\begin{equation}
	r_P=2^{-1/6}(R_r^2\delta_{L,na})^{1/3},\qquad
	z_P=2^{-2/3}(R_r^2\delta_{L,na})^{1/3},
\end{equation}
with typically $\epsilon_P \approx 0.1$-$0.2$. The distance from the magnetic null to $P$ and the effective
curvature radius are
\[
  d_P = \sqrt{\frac{3}{2}}\,r_P
      = \left(\frac{R_r}{\epsilon_P B_{\mathrm{cusp}}}\right)^{1/2}
        \left(\frac{m_i T_i}{e}\right)^{1/4},
  \qquad
  R_c = c_R d_P .
\]
The local field used in the shear and Bohm estimates is
\[
  B_P = \sqrt{2}\,\frac{B_{\mathrm{cusp}}d_P}{R_r}.
\]

Including collisional replenishment above the ion barrier gives
\begin{equation}
\tau_{na}^{tot}=\tau_{na}+G_i\tau_{ii}
\left[\exp\left(\frac{\max(\Phi_{\rm eff},0)}{T_i}\right)-1\right],
\end{equation}
where
\begin{equation}
\Phi_{\rm eff}=\min_{\alpha,k}\Phi_{\alpha,\rm eff}^{k} .
\end{equation}

\medskip
\textit{Electron confinement.}

The axial loss of magnetized electrons is described by the electron Pastukhov-Cohen confinement time [13],
\begin{equation}
	\tau_{eP}=\tau_{ee}\frac{\sqrt{\pi}}{4}\frac{2R_{Me}+1}{2R_{Me}}
	\ln(4R_{Me}+2)\left(\frac{\Delta\phi}{T_e}\right)
	\exp\left(\frac{\Delta\phi}{T_e}\right) .
\end{equation}

Here
\begin{equation}
	\Delta\phi=\phi_0-\phi_W,
\end{equation}
$R_{Me}$ is the effective mirror ratio for magnetized electrons and, in the numerical examples, $R_{Me}=R_M$. 

The electrons become non-adiabatic in a much smaller central subregion than the ions. Assuming the same magnetic-moment breakdown criterion for both species,
\begin{equation}
	\frac{\delta_{L,e}}{\delta_{L,na}}=\left(\frac{m_eT_e}{m_iT_i}\right)^{3/4},
\end{equation}
and
\begin{equation}
	\delta_{p,e}=\sqrt{\frac{R_r^2\delta_{L,e}}{2R_z}} .
\end{equation}
For a biconic cusp,
\begin{equation}
	V_{na,e}=\pi R_r^2\delta_{L,e}\left[\ln\left(\frac{2R_z}{\delta_{L,e}}\right)+1\right],
\end{equation}
with twice this value for a Novatron central cell. The corresponding volume fraction is
\begin{equation}
	\epsilon_e=\frac{V_{na,e}}{V_{na}} .
\end{equation}

The direct electron loss rate from this subregion is
\begin{equation}
	F_{na,e}=\sum_{k=1}^{N_L}\Gamma_{Le}^k\,2\pi {R_r}\delta_{L,e}
	+\sum_{k=1}^{N_p}\Gamma_{pe}^k\,\pi\delta_{p,e}^2,
\end{equation}
where
\begin{equation}
	\Gamma_{\alpha e}^k=\Gamma_{\alpha e0}^k\exp\left(-\frac{\Delta\phi}{T_e}\right),
\end{equation}
and
\begin{equation}
	\Gamma_{\alpha e0}^k=\gamma_{\alpha e}n_{na}\sqrt{\frac{8eT_e}{\pi m_e}},
\end{equation}
with
\begin{equation}
	\gamma_{Le} = \frac{3\sqrt{3}\chi}{16}
	\left(\frac{\delta_{L,e}}{2R_r}\right)^{1/3},
	\qquad
	\gamma_{pe} = \frac{R_r}{2R_z}\gamma_{Le} .
\end{equation}
The direct electron effusion time is
\begin{equation}
	\tau_{na,e}=\frac{n_{na}V_{na,e}}{F_{na,e}} .
\end{equation}
Including collisional replenishment above the electron barrier gives
\begin{equation}
	\tau_{na,e}^{tot}=\tau_{na,e}+G_e\tau_{ee}
	\left[\exp\left(\frac{\Delta\phi}{T_e}\right)-1\right] .
\end{equation}
The factors $G_i$ and $G_e$ are order-unity algebraic prefactors; in the numerical examples $G_i=G_e=1$.

\medskip
\textit{Ambipolar potential.}

For specified external potentials $\Phi_\alpha^k$ and wall potential $\phi_W$,
all barriers are determined by the single characteristic cusp potential
$\phi_0$, whose value is obtained from the global ambipolarity condition
\begin{equation}
	\frac{1-f}{\tau_{Coul}(\Phi_{\rm eff})}+\frac{f}{\tau_{na}^{tot}}
	=\frac{1-f\epsilon_e}{\tau_{eP}(\Delta\phi)}+\frac{f\epsilon_e}{\tau_{na,e}^{tot}} .
\end{equation}
For a common external potential $\Phi$ at the relevant cusp throats,
\begin{equation}
	\Phi_{\rm eff}+\Delta\phi=\Phi-\phi_W .
\end{equation}
The two relations above, together with the species-specific loss expressions,
form one self-consistent system for $\phi_0$, valid from the unplugged case to
strong ion plugging.

\medskip
\textit{Bulk-to-inner-region transport.}

The effective outer radius of the bulk plasma is parameterized as $a=\rho R_r$. In the numerical examples we use $\rho=0.5$, so that the local linear cusp-field model gives $B_a\approx\rho B_{cusp}=B_{cusp}/2$ at this boundary. The electron Larmor radius $r_{Lea}$ is evaluated using $B_a$.

The classical radial particle confinement time is
\begin{equation}
	\tau_{class}=\frac{1-\delta}{17}\frac{a^2}{r_{Lea}^2}
	\left(1+\frac{T_i}{T_e}\right)^{-1}\tau_{ei},
\end{equation}
where $\delta=d_P/a=d_P/(\rho R_r)$, $d_P=\sqrt{r_P^2+z_P^2}$, and $r_{Lea}$ is the electron Larmor radius at the outer plasma boundary $a$.

The density-gradient scale is determined self-consistently. Using the
bulk density $n$ and the ion non-adiabatic-region density $n_{na}$
defined in Section 2.2, we write
\begin{equation}
x\equiv\frac{n_{na}}{n}
=
\left[
{\left(\frac{\rho R_r}{d_P}\right)^2-1}
\right]
\frac{\tau_{na}^{tot}}{\tau_{tr}}.
\end{equation}

We then define
\begin{equation}
g_n=\max(1-x,0),
\qquad
L_n=\frac{d_P}{g_n} \; .
\end{equation}

The density balance, Eqs.~(D38) and (D39), and the ambipolarity
condition (D35) are solved simultaneously using the transfer
rate (D2). For each trial value $g_n>0$, we evaluate
$L_n=d_P/g_n$ and $\ell_h=\min(L_n,a-d_P)$ before calculating
the turbulent diffusivity and the corresponding diffusion time.
At $g_n=0$ we take $1/L_n=0$, $\ell_h=a-d_P$ and
$1/\tau_{\rm tr}=0$.

For $g_n>0$, the shear-modified turbulent diffusivity is
\begin{equation}
  D_{\mathrm{turb}} \approx
  \frac{D_q}{1+(\omega_E/\gamma_0)^2}.
\end{equation}

For $T_e=T_i$ and $k_cr_P \geq 1$, the mixing-length estimate of Section~2.4.4 gives
the relative density fluctuation level
\[
  \frac{|\tilde n|}{\langle n\rangle}
  \approx
  \epsilon_P\sqrt{\frac{c_R}{12}}\,g_n^{1/2}
  \left(\frac{g_n}{2}+\frac{2}{c_R}\right).
\]
The corresponding unsheared diffusivity is
\begin{equation}
	D_q \approx
	\frac{\epsilon_P^{3/2}c_R^{1/2}R_r^{1/2}} {6g_n^{1/2}}	
	(\frac{g_n}{2}+\frac{2}{c_R})^2	
	(\frac{e}{m_i})^{1/4}
	\frac{T_i^{3/4}}{B_{cusp}^{1/2}}
\end{equation}

If $k_c r_P < 1$, with $k_c r_{Li,P} = 4\sqrt{2c_R g_n}/(4+c_R g_n)$ and
$r_{Li,P} = \epsilon_P r_P$, we instead set $\lambda = r_P$, so that
$|\tilde n|/\langle n\rangle \approx r_P/L_n$ and $D_q \approx \gamma_0 r_P^2$. If the relative density fluctuation level is prescribed instead,
$D_q$ is obtained directly from Eq.~(63).

The turbulent transport time is then
\begin{equation}
  \tau_{\mathrm{turb}}
  \approx \frac{(a-d_P)^2}{5.8D_{\mathrm{turb}}}
  \approx \frac{(a-d_P)^2}{5.8D_q}
  \left[1+\left(\frac{\omega_E}{\gamma_0}\right)^2\right].
\end{equation}

For $g_n=0$, the hollow-profile interchange drive vanishes and we set
$D_{\rm turb}=0$, or equivalently $\tau_{\rm turb}\rightarrow\infty$.

With $\Delta\phi_r\approx\xi_\phi T_e$, the shearing rate is
\begin{equation}
  \omega_E \approx \frac{2|\xi_\phi| T_e}{B_P\ell_h^2},
  \qquad
  \ell_h=\min(L_n,a-d_P) \; .
\end{equation}
The relative layer width is $\ell_h/(a-d_P)$.

The characteristic interchange growth rate, with $L_n$ denoting the density gradient scale length, is
\begin{equation}
	\gamma_0=\frac{c_s}{\sqrt{R_cL_n}},
\end{equation}
with

\begin{equation}
	c_s=\sqrt{\frac{e(T_e+3T_i)}{m_i}} \; .
\end{equation}

For comparison, the Bohm diffusivity and the corresponding
transport time are evaluated using the same local field $B_P$:
\[
  D_{\mathrm{Bohm}}=\alpha\frac{T_i}{B_P},
  \qquad
  \tau_{\mathrm{Bohm}}
  \approx \frac{(a-d_P)^2}{5.8D_{\mathrm{Bohm}}}
  = \frac{(a-d_P)^2 B_P}{5.8\alpha T_i}.
\]
Here $\alpha=1/16$ in the numerical examples. Lengths are in metres,
magnetic fields in tesla and temperatures in eV. The Bohm time is
listed for comparison; Eq.~(D2) uses $\tau_{\mathrm{turb}}$ from
Eq.~(D42).

\end{document}